\RequirePackage{xcolor}
\documentclass[letterpaper, 10 pt, conference]{cls/ieeeconf}

\IEEEoverridecommandlockouts                              

\let\labelindent\relax

\usepackage[noadjust]{cite}
\usepackage{enumitem}
\usepackage{amsmath,amssymb,amsfonts,amsthm,dsfont} 
\usepackage{mathtools}
\usepackage{booktabs}
\usepackage{multirow}
\mathtoolsset{showonlyrefs}

\usepackage{algorithm}
\usepackage[noend]{algpseudocode}
\algnewcommand{\Output}{\item[\algorithmicoutput]}
\algnewcommand{\algorithmicoutput}{\textbf{Output:}}

\usepackage{verbatim}
\usepackage[normalem]{ulem}
\usepackage{bibunits}
\defaultbibliographystyle{IEEEtran}
\defaultbibliography{ref/Safe_VI}

\usepackage{graphicx}
\graphicspath{{fig/}}
\usepackage{caption}
\usepackage{subcaption}
\usepackage[breaklinks=true, colorlinks, bookmarks=true]{hyperref}

\newtheorem{theorem}{Theorem}[section]

\newtheorem{proposition}[theorem]{Proposition} 
\theoremstyle{definition}

\newtheorem{assumption}[theorem]{Assumption}
\newtheorem{problem}{Problem}
\theoremstyle{remark}

\newtheorem{remark}[theorem]{Remark}

\newcommand{\oprocendsymbol}{\hbox{$\bullet$}}
\newcommand{\oprocend}{\relax\ifmmode\else\unskip\hfill\fi\oprocendsymbol}

\newcommand{\ba}{\begin{align}}
\newcommand{\ea}{\end{align}}

\DeclareMathOperator*{\tr}{tr}

\DeclareMathOperator*{\argmax}{argmax}
\DeclareMathOperator*{\argmin}{argmin}

\newcommand{\SO}{\operatorname{SO}}
\newcommand{\so}{\mathfrak{so}}
\newcommand{\grad}{\operatorname{grad}}
\newcommand{\Div}{\operatorname{div}}

\renewcommand{\d}[1]{\ensuremath{\operatorname{d}\!{#1}}}
\renewcommand{\mid}{\, | \,}

\usepackage[compact]{titlesec}

\newcommand{\calB}{{\cal B}}
\newcommand{\calC}{{\cal C}}
\newcommand{\calD}{{\cal D}}

\newcommand{\calG}{{\cal G}}

\newcommand{\calJ}{{\cal J}}
\newcommand{\calK}{{\cal K}}

\newcommand{\calN}{{\cal N}}

\newcommand{\calP}{{\cal P}}

\newcommand{\calR}{{\cal R}}
\newcommand{\calS}{{\cal S}}

\newcommand{\calZ}{{\cal Z}}

\newcommand{\bfe}{\mathbf{e}}

\newcommand{\bfm}{\mathbf{m}}
\newcommand{\bfn}{\mathbf{n}}

\newcommand{\bfr}{\mathbf{r}}

\newcommand{\bft}{\mathbf{t}}
\newcommand{\bfu}{\mathbf{u}}

\newcommand{\bfw}{\mathbf{w}}

\newcommand{\bfz}{\mathbf{z}}

\newcommand{\bfalpha}{\boldsymbol{\alpha}}
\newcommand{\bfbeta}{\boldsymbol{\beta}}

\newcommand{\bfepsilon}{\boldsymbol{\epsilon}}

\newcommand{\bfeta}{\boldsymbol{\eta}}

\newcommand{\bfnu}{\boldsymbol{\nu}}

\newcommand{\bfomega}{\boldsymbol{\omega}}
\newcommand{\bfxi}{\boldsymbol{\xi}}

\newcommand{\bbR}{\mathbb{R}}

\newcommand{\frg}{\mathfrak{g}}

\allowdisplaybreaks

\title{\LARGE \bf Lie-Group Particle Flow for the Perspective-n-Point Problem}

\author{Yinzhuang Yi \qquad Nikolay Atanasov \qquad Jorge Cort{\'e}s
\thanks{We gratefully acknowledge support from ONR Award N00014-23-1-2353 and NSF FRR CAREER 2045945.}%
\thanks{The authors are with the Contextual Robotics Institute, UC San Diego, {\tt \{yiyi,natanasov,cortes\}@ucsd.edu}.}%
}

\begin{document}
	\maketitle
	\thispagestyle{empty}
	\begin{abstract}
        Estimation of variables that belong to a Lie group, such as orientations and poses, arises in many computer vision and robotics problems. Traditionally, these problems are addressed using maximum likelihood estimation or maximum a posteriori estimation. Few methods consider a Bayesian formulation, estimating the complete posterior density rather than only its mode. This paper formulates continuous-time particle flow on a Lie group to estimate the Bayesian posterior density by minimizing the Kullback-Leibler (KL) divergence between the particles and the true posterior. We derive the flow as a preconditioned Wasserstein gradient flow on the KL objective. To avoid formulating Brownian motion on the Lie group, we lift the flow to phase space, leading to a Lie-group kinetic particle flow approach. We apply our method to the perspective-n-point (PnP) problem and show that it achieves comparable accuracy to the current SQPnP method used in OpenCV with known data association, but also captures multi-modal posteriors induced under unknown data association.
	\end{abstract}

	\section{Introduction}

Bayesian inference is an important probabilistic estimation methodology, widely used in estimation theory \cite{barfoot2017state}, computer vision \cite{urban2016mlpnp}, and statistical learning \cite{khan2023bayesian}. In Bayesian inference problems, prior knowledge of the unknown variables $P$ is represented by a prior probability density function (PDF) $p(P)$, while information provided by an observation $\bfz$ is modeled by a likelihood PDF $p(\bfz \mid P)$. The objective is to infer the posterior PDF $p(P \mid \bfz)$, obtained according to Bayes' rule.
Classical approaches to Bayesian inference include the Kalman filter \cite{kalman1960new}, which assumes linear observations and additive Gaussian noise, and its extension to nonlinear observation models, the extended Kalman filter (EKF) \cite{barfoot2017state}. Alternatively, particle filtering methods \cite{gordon1993novel} and sequential Monte Carlo techniques \cite{neal2011mcmc} approximate the posterior PDF using weighted samples, avoiding reliance on parametric density representations.

Variational inference (VI) \cite{jordan1999introduction} recasts Bayesian inference as an optimization problem in which a variational density $q(P)$ is optimized to approximate the posterior density $p(P \mid \bfz)$, typically by minimizing the Kullback-Leibler (KL) divergence between them. Many effective methods to VI have been developed \cite{bishop2006pattern}. A particularly popular class of methods is particle-based VI \cite{liu2016stein, yi2025spf, geffner2023langevin}, where the variational density is represented by a finite set of particles evolving, according to particle dynamics. Examples of such methods include the Stein variational gradient descent (SVGD) \cite{liu2016stein}, diffusion-based VI \cite{geffner2023langevin}, and Wasserstein VI \cite{lambert2022wass}.

\begin{figure}[t]
\centering
\includegraphics[width=0.50\linewidth,trim=95mm 50mm 95mm 50mm, clip]{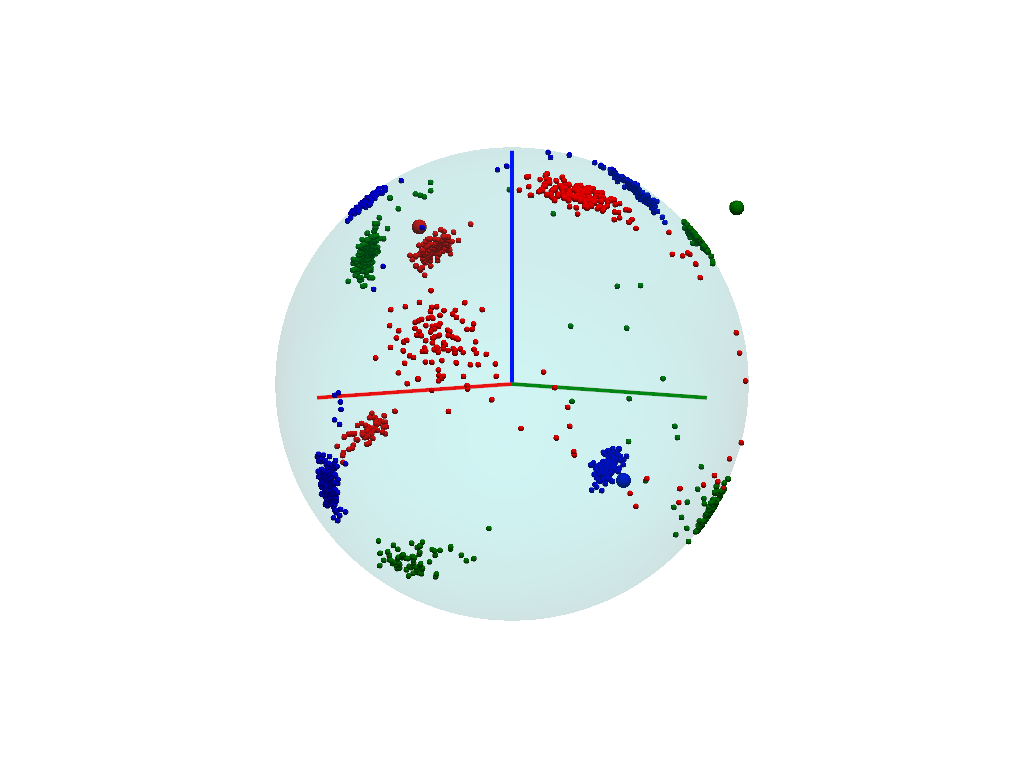}%
\caption{Results of the proposed Lie-group kinetic particle flow for the noiseless four-point PnP problem in Section~\ref{sec: eval}. The {\color{red}red}, {\color{green}green}, and {\color{blue}blue} dots represent the $x$, $y$, and $z$ axes specified by a rotation matrix. The dots on the sphere represent the particles, while the three dots outside show the ground-truth camera orientation.}
\label{fig: pf_demo}
\end{figure}

In this paper, we consider a VI problem formulated on a matrix Lie group $\calG$. A representative example of such a matrix Lie group is the special orthogonal group $\SO(3)$, which is widely used to model orientation in robot state estimation \cite{lee2019space}. VI on Lie groups can be approached using constrained VI methods, which typically rely on penalization techniques \cite{tabor2025csvd}, Lagrange multiplier formulations \cite{heiden2022probabilistic}, or projection-based methods \cite{zhang2022sampling}. However, these approaches generally guarantee constraint satisfaction only at the level of variational density samples. Although methods exist that enforce constraint satisfaction at the density level, they either achieve exact satisfaction only asymptotically \cite{chamon2024constrained} or require solving online optimization problems \cite{yi2025spf}. As an alternative, one may construct a variational density whose support lies entirely on the Lie group, such as the matrix Fisher density studied in \cite{lee2019space}, and apply a parametric VI approach described in \cite{bishop2006pattern}. This ensures that the variational density remains supported on the Lie group. 

The approximation capacity of constrained VI is limited by the selected variational density. To achieve both strict geometric consistency and high expressive capacity, normalizing flow methods \cite{rezende2015variational} have been extended to Lie groups, including both discrete flows, defined as a composition of multiple invertible transformations, with the output of each composed transformation lying exactly on the Lie group \cite{liu2023delving}, and continuous normalizing flows, which are governed by differential equations defined on the tangent space of the Lie group \cite{mathieu2020riemannian}. However, these methods are not well-suited for estimation tasks, since the normalizing flow defines a fixed transformation for a given observation. Consequently, each new observation requires re-optimizing the flow, making the approach computationally expensive for online estimation. A particle-based alternative is the extension of SVGD to $\mathrm{SE}(3)$ \cite{li2026stein}. However, constructing the kernel requires pairwise operations among all particles, resulting in a computational cost that scales poorly with the number of particles.

Our objective is to develop a particle-based VI method that admits an explicit expression for the particle dynamics while inherently preserving the Lie group geometry. This motivates the use of gradient flow methods \cite{chen2023gradient}, where the choice of Riemannian metric in the space of PDFs is crucial. Compared with the Fisher-Rao metric, the Wasserstein metric enables a more direct derivation of particle drifts in Euclidean spaces \cite{jordan1998fokker}, whereas the former generally yields tractable drifts only for specific families of variational densities \cite{yi2025variational}. However, Wasserstein particle flows usually involve a Brownian motion term that is difficult to handle on Lie groups. This can be addressed by using a kinetic particle flow formulation \cite{ma2021there} under the Wasserstein metric, which lifts the dynamics to phase space via an auxiliary velocity variable. In this formulation, the configuration evolves deterministically, while the Brownian term appears only in the velocity dynamics. This is particularly convenient on Lie groups, since the Lie algebra is linearly isomorphic to a Euclidean space. We therefore formulate a Lie-group equivalent of the preconditioning operator introduced in \cite{ma2021there}. The resulting flow coincides with the Lie-group kinetic Langevin flow analyzed in \cite{kong2024convergence}.

This paper makes two contributions. First, we formulate the Lie-group kinetic particle flow from a variational inference perspective. By constructing the target density as the joint density of the posterior and a standard isotropic Gaussian on the velocity, and introducing a preconditioning operator, we show that the Lie-group kinetic particle flow can be derived as a preconditioned Wasserstein particle flow, thereby establishing a connection between the proposed flow and VI. Second, we show an application of the proposed method to the perspective-n-point (PnP) orientation estimation problem (see Fig.~\ref{fig: pf_demo}) and demonstrate that it achieves accuracy comparable to the current SQPnP method \cite{terzakis2020pnp} used in \textit{OpenCV}, while also capturing the multi-modality induced by unknown data associations in the PnP problem. 

    \section{Preliminaries}
\label{sec: prelim}
We introduce mathematical background on matrix Lie groups \cite{hall2013lie} and the statistical manifold \cite{chen2023gradient}, which will be needed for our formulation of Lie group particle flow.

\subsection{Matrix Lie Groups}\label{subsec: intro_lie_group}

A matrix Lie group $\calG$ is a subgroup of the general linear group $\text{GL}(n, \bbR)$ of $n \times n$ invertible real matrices. A matrix Lie group is also a smooth embedded submanifold without boundary in $\bbR^{n \times n}$. Given $P \in \calG$, the set of tangent vectors to $\calG$ at $P$ is denoted by $T_P \calG$. The tangent bundle $T\calG$ is the set of all $(P, U)$ with $P \in \calG$ and $U \in T_P \calG$. Every matrix Lie group $\calG$ is associated with a Lie algebra $\frg$, which is the tangent space $T_E \calG$ at the identity element $E \in \calG$. A Lie algebra is a vector space equipped with a Lie bracket operator $[\cdot, \cdot]: \frg \times \frg \to \frg$ satisfying bilinearity, skew-symmetry, and the Jacobi identity. We endow $\frg$ with an inner product $\langle \cdot, \cdot \rangle: \frg \times \frg \to \bbR$. An element $\bfxi \in \frg$ is linked to an element $P \in \calG$ via the exponential map $\exp_{\calG}: \frg \to \calG$, defined by $\exp_{\calG}(\bfxi) = c_{\bfxi}(1)$, where $c_{\bfxi}: \bbR \to \calG$ is the unique one-parameter subgroup of $\calG$ satisfying $\dot{c}_{\bfxi}(0) = \bfxi$.
\begin{assumption}[Geometry Assumptions]\label{assum: compact_group}
    We assume the Lie group $\calG$ is finite-dimensional, connected, and compact. 
\end{assumption}

The left translation $L_P: \calG \to \calG$ with $P \in \calG$ is defined as $L_P(H) = PH$. Its tangent map at $H \in \calG$, denoted by $T_H L_P: T_H \calG \to T_{PH} \calG$, is the differential of $L_P$ at $H$ and is a linear isomorphism. Consequently, every tangent vector in $T_P \calG$ can be written as $T_E L_P(\bfxi) = P \bfxi$ for some $\bfxi \in \frg$. 

We equip the matrix Lie group $\calG$ with a left-invariant Riemannian metric $g$, defined for each $P \in \calG$ by $g_P(U, V) = \langle P^{-1}U, P^{-1}V \rangle$ for all $U, V \in T_P \calG$.

We endow $\calG$ with the left-invariant Haar measure $\mu$, defined as in \cite{applebaum2014probability}. Since $\mu$ is unique up to positive scaling \cite{applebaum2014probability}, Assumption~\ref{assum: compact_group} allows us to normalize it so that $\int_{\calG} \mu(\d P) = 1$. Then, the uniform density on $\calG$ is $p_u(P) = 1$. We denote by $L^1(\calG, \mu)$ the space of absolutely integrable functions on $\calG$ with respect to the Haar measure. Consequently, any probability measure on $\calG$ that is absolutely continuous with respect to $\mu$ can be characterized uniquely by a nonnegative, integrable PDF with unit mass.

A Lie group of particular interest in this paper is the special orthogonal group $\SO(n) \coloneqq \{ R \in \bbR^{n \times n} \mid R^{\top} R = I, \det(R) = 1 \}$. Its Lie algebra $\so(n)$ is the space of $n \times n$ skew-symmetric matrices, $\so(n) \coloneqq \{ \bfomega \in \bbR^{n \times n} \mid \bfomega^{\top} = -\bfomega \}$. The elements of $ \SO(n)$, called rotation matrices, arise in many applications \cite{terzakis2020pnp,lee2019space} as representations of orientations and coordinate transformations.

\subsection{Statistical Manifold}\label{subsec: intro_statistical_manifold}

The space of PDFs on a Lie group $\calG$ is defined as $\calP = \{ p(P) \in C^{\infty}(\calG, \mu) \mid  \int_{\calG} p(P) \mu(\d P) = 1, \; p(P) > 0 \}$. The tangent space $T_q\calP$ at $q \in \calP$ is given by $T_q \calP = \{ \sigma(P) \in C^{\infty}(\calG, \mu) \mid \int_{\calG} \sigma(P) \mu(\d P) = 0 \}$. The cotangent space $T^*_q\calP$ is the dual of $T_{q}\calP$.  The duality pairing $\langle \cdot, \cdot \rangle_{\calP}: T^*_q\calP \times T_{q}\calP \to \bbR$ is a bilinear map relating any $\psi \in T^*_q\calP$ and $\sigma \in T_{q}\calP$ as $\langle \psi, \sigma \rangle_{\calP} = \int_{\calG} \psi(P) \sigma(P) \mu(\d P)$. The KL divergence between two PDFs $q,p \in \calP$ is defined as $D_{KL} \big( q \| p \big) = \int_{\calG} q(P) \log \left(\frac{q(P)}{p(P)} \right) \mu(\d P)$. Its first variation with respect to $q \in \calP$ is an element of the cotangent space $T^*_q\calP$, given by $\frac{\delta D_{KL}(q || p)}{\delta q} = 1 + \log \frac{q}{p}$. Given a metric tensor at $q$, denoted by $M(q) : T_{q}\calP \to T^*_q\calP$, we can express the Riemannian metric $g_q : T_{q}\calP \times T_{q}\calP \to \bbR$ as $g_q(\sigma_1, \sigma_2) = \langle M(q)\sigma_1, \sigma_2 \rangle_{\calP}$. The gradient of the KL divergence under the Riemannian metric, denoted by $\nabla_{q}D_{KL}(q || p)$, is defined as: $g_q(\nabla_{q}D_{KL}(q || p), \sigma) = \bigl \langle \frac{\delta D_{KL}(q || p)}{\delta q}, \sigma \bigr \rangle_{\calP}$, for any $\sigma \in T_{q}\calP$. Equivalently, $\nabla_{q}D_{KL}(q || p) = M^{-1}(q) \frac{\delta D_{KL}(q || p)}{\delta q}$.

\section{Problem Formulation}
\label{sec: problem}
Consider a Bayesian inference problem where $P \in \calG$ is a random variable of interest defined on a matrix Lie group $\calG$ with prior PDF $p(P)$. Given a measurement $\bfz \in \bbR^m$ with likelihood PDF $p(\bfz | P)$, the posterior PDF of $P$ conditioned on $\bfz$ is determined by Bayes' theorem \cite{barfoot2017state}:
\begin{equation} \label{prob: bayes_rule}
    p(P \mid \bfz) = \frac{p(\bfz \mid P) p(P)}{p(\bfz)}, 
\end{equation}
where $p(\bfz)$ is the marginal measurement PDF, computed as $p(\bfz) = \int_{\calG} p(\bfz | P) p(P) \mu(\d P)$. Computing the posterior PDF in \eqref{prob: bayes_rule} is often intractable, since the marginal density $p(\bfz)$ may not admit a closed-form expression. As a result, approximation methods are needed to calculate it. 

VI methods \cite[Ch.~10]{bishop2006pattern} approximate the posterior in \eqref{prob: bayes_rule} using a PDF $q(P)$ with a tractable expression, termed variational density. VI formulates this approximation as a problem whose objective is to minimize the KL divergence $D_{KL} \big( q(P) \| p(P | \bfz) \big)$ between the posterior density $p(P | \bfz)$ and the variational density $q(P)$. We make the following assumption on the variational density. 

\begin{assumption}[Variational Density Family]
\label{assum: valide_densities}
  The variational density $q(P)$ belongs to the statistical manifold $\calP$.
\end{assumption}

The assumption above ensures that the variational density is a valid PDF, supported on $\calG$. We formulate the VI problem on the Lie group as follows.

\begin{problem}\label{pr: manifold_vi}
    Given a prior PDF $p(P)$, a measurement $\bfz$, and the measurement likelihood $p(\bfz |P)$, find a variational density $q(P)$ that solves the optimization problem:
    \begin{equation}
    \label{eq: vi_objective}
		\min_{q(P) \in \calP} \, \, D_{KL} \big( q(P) \| p(P | \bfz) \big).
    \end{equation}
\end{problem}

    \section{Lie-Group Kinetic Particle Flow}
\label{sec: Lie_flow}

We present a particle flow approach to Problem~\ref{pr: manifold_vi}. We begin by constructing a gradient flow in the space of PDFs, in which an initial variational density is modified by following the steepest descent direction of the KL divergence functional, yielding a continuous-time trajectory of the variational density whose asymptotic limit is a solution to the VI problem. However, implementing the gradient flow directly is challenging since it is defined over the infinite-dimensional space of PDFs. In practice, the variational density can be represented by a finite set of samples drawn from it, referred to as \emph{particles}. The evolution of the variational density can then be characterized through the evolution of these particles. The Liouville equation relates the evolution of the variational density to that of the particles \cite{wibisono2017information}.
 
\subsection{Gradient Flow and Liouville Equation}
\label{sec: gradient_flow}

In the Euclidean setting, where $\calG = \bbR^n$, Problem~\ref{pr: manifold_vi} can be approached using the Wasserstein particle flow \cite{jordan1998fokker}. On a matrix Lie group, however, the intrinsic curvature makes the standard Brownian motion term difficult to formulate. To address this, we draw inspiration from the Euclidean kinetic particle flow \cite{ma2021there} and lift the state space to the phase space. Using the identification $T\calG \cong \calG \times \frg$ induced by the tangent map $T_P L_{P^{-1}}$, we work on the left-trivialized tangent bundle. Since $\frg$ is isomorphic to a Euclidean space, this provides a convenient way to circumvent the non-flat geometry of $\calG$. We therefore augment the state variable $P \in \calG$ with a velocity variable $\bfxi \in \frg$ and consider the optimization problem:
\begin{equation}
\label{eq: vi_phase}
    \min_{q(P, \bfxi) \in \calP_e} \, \, D_{KL}( q(P, \bfxi) \| p(P, \bfxi | \bfz)).
\end{equation}
Here $q(P, \bfxi)$ is the variational density on $\calG \times \frg$, equipped with the product measure $\mu \times \d \bfxi$, where $\d \bfxi$ denotes the Lebesgue measure on the vector space $\frg$. Accordingly, we define the extended statistical manifold $\calP_e = \{ p(P, \bfxi) \in C^{\infty}(\calG \times \frg, \mu \times \d \bfxi) \mid \; p(P, \bfxi) > 0, \; \int_{\calG \times \frg} p(P, \bfxi) \mu(\d P) \d \bfxi = 1, \; \int_{\calG \times \frg} p(P, \bfxi) \langle \bfxi, \bfxi \rangle \mu(\d P) \d \bfxi < \infty \}$. The extended target density $p(P, \bfxi | \bfz)$ is defined by $p(P, \bfxi | \bfz) = p(P | \bfz) p(\bfxi)$. To respect the Lie group structure, we choose the velocity PDF on $\frg$ as $p(\bfxi) \propto \exp \left( -\frac{1}{2} \langle \bfxi, \bfxi \rangle \right)$. Then, the marginal $\int_{\frg} p(P, \bfxi | \bfz) \d \bfxi$ coincides with the posterior density $p(P | \bfz)$.

We use the Wasserstein metric on the statistical manifold, whose inverse metric tensor satisfies \cite{chen2023gradient}:
\begin{equation}
    M^{-1}(q) \psi = - \Div_{\calG \times \frg} \left( q(P, \bfxi) \begin{pmatrix} \grad_P \psi \\ \grad_{\bfxi} \psi \end{pmatrix} \right), \, \forall \psi \in T^*_{q}\calP, 
\end{equation}
where $\Div_{\calG \times \frg}$ denotes the Riemannian divergence operator defined on $\calG \times \frg$, while $\grad_P$ and $\grad_{\bfxi}$ denote the Riemannian gradients with respect to $P$ and $\bfxi$. The gradient flow of the KL divergence with respect to this metric is:
\begin{equation}\label{prelim: gradient_flow}
    \frac{\partial q(P, \bfxi; t)}{\partial t} =  \Div_{\calG \times \frg} \bigg( q(P, \bfxi; t) \bigg( \begin{matrix} \grad_P \log \left( \frac{q(P, \bfxi; t)}{p(P, \bfxi | \bfz)} \right) \\
    \grad_{\bfxi} \log \left( \frac{q(P, \bfxi; t)}{p(P, \bfxi | \bfz)} \right) \end{matrix} \bigg)\!\! \bigg).
\end{equation}

With the evolution of the variational density specified by the gradient flow \eqref{prelim: gradient_flow}, we now introduce the Liouville equation \cite{wibisono2017information}, which describes the relationship between the evolution of the variational density and that of the particles.

Consider a random process $(P(t), \bfxi(t)) \in \calG \times \frg$ governed by the ordinary differential equation (ODE):
\begin{equation} \label{prelim: particle_dynamics}
    \frac{\d (P(t), \bfxi(t))}{\d t} = \phi(P(t), \bfxi(t), t),
\end{equation}
where $\phi(P(t), \bfxi(t), t)$ is the particle drift. Then, the PDF $q(P, \bfxi; t)$ evolves according to the Liouville equation \cite{wibisono2017information}: 
\begin{equation}
\label{prelim: liouville}
	\frac{\partial q(P, \bfxi; t)}{\partial t} = - \Div_{\calG \times \frg} \big( q(P, \bfxi; t) \phi(P, \bfxi, t) \big). 
\end{equation}
The Liouville equation \eqref{prelim: liouville} establishes a mapping between the gradient flow in density space \eqref{prelim: gradient_flow} and the particle drift $\phi(P, \bfxi, t)$. We impose the following assumption to ensure that the Liouville equation holds in our setting.

\begin{assumption}[Conservation of Probability Mass] \label{assum: mass_conservation}
    Let $\calB(r) \coloneqq \{ \bfxi \in \frg: \langle \bfxi, \bfxi \rangle \leq r^2 \}$ denote the closed metric ball of radius $r > 0$ in $\frg$ centered at the origin $\mathbf{0}$. We assume the following non-flux boundary condition for all $t$:
    \begin{equation}
        \lim_{r \to \infty} \oint_{\partial \calB(r)} \int_{\calG} q(P, \bfxi; t) \langle \phi_{\bfxi}(P, \bfxi, t), \hat{\bfn}(\bfxi) \rangle \mu(\d P) \d{}_{s} \bfxi = 0,
    \end{equation}
    where $\d{}_{s}$ denotes the induced surface measure on $\partial \calB(r)$, $\phi_{\bfxi}(P, \bfxi, t)$ denotes the $\bfxi$ component of the drift, and $\hat{\bfn}(\bfxi)$ is the outward unit normal vector to $\partial \calB(r)$ at $\bfxi$.  
\end{assumption}

This assumption ensures that the trajectories $q(P, \bfxi; t)$ governed by the Liouville equation \eqref{prelim: liouville} remain in $\calP$ \cite{lee2012smooth}.

\begin{remark}[Derivation of Boundary Condition]
To clarify how the geometry of the product space $\calG \times \calB(r)$ leads to this condition, we note that $\calG$ is a smooth Riemannian manifold without boundary. It follows from \cite{lee2012smooth} that $\partial (\calG \times \calB(r)) = \calG \times \partial \calB(r)$. For all $(P, \bfxi) \in \calG \times \partial \calB(r)$, by the definition of the outward unit normal vector $\hat{n}(P, \bfxi) = (\hat{N}(P), \hat{\bfn}(\bfxi)) \in T_{(P, \bfxi)} (\calG \times \frg)$, we have $g_P(\hat{N}(P), U) + \langle \hat{\bfn}(\bfxi), \bfeta \rangle = 0$ for all $(U, \bfeta) \in T_{(P, \bfxi)} (\calG \times \partial \calB(r))$. By testing a vector $(U, \mathbf{0})$, the orthogonality condition reduces to $g_P(\hat{N}(P), U) = 0$. Since this must hold for all $U \in T_P \calG$, the positive-definiteness of the Riemannian metric $g_P$ implies $\hat{N}(P) = 0$. 
\oprocend
\end{remark}

Under the gradient flow \eqref{prelim: gradient_flow}, the Liouville equation yields the particle drift
\begin{equation} \label{pf: wass_pf}
    \phi(G, \bfxi, t) = - \begin{pmatrix} \grad_P \log \left( \frac{q(P, \bfxi; t)}{p(P, \bfxi | \bfz)} \right) \\
    \grad_{\bfxi} \log \left( \frac{q(P, \bfxi; t)}{p(P, \bfxi | \bfz)} \right) \end{pmatrix}. 
\end{equation}
The corresponding particle evolution is governed by \eqref{prelim: particle_dynamics}, referred to as the \textit{particle flow}.

However, this particle flow is not directly implementable, as it requires exact knowledge of the variational density $q(P, \bfxi; t)$ at all times $t$. To address this issue, we exploit the structure of the Euclidean kinetic particle flow in \cite{ma2021there}, where the particle dynamics decompose into deterministic evolution of the position variable driven by the velocity variable and stochastic evolution of the velocity variable. This decomposition is particularly convenient on Lie groups, since the Lie algebra is linearly isomorphic to Euclidean space. In Euclidean space, this decomposition is obtained by introducing a preconditioning matrix into the drift \eqref{pf: wass_pf}. We now derive the corresponding Lie group analog.

\subsection{Lie-Group Kinetic Particle Flow}

To develop a Lie group analog of the Euclidean kinetic particle flow \cite{ma2021there}, we introduce a Lie group-adapted preconditioning operator $\calK$ and show that the cross-derivative terms cancel because their difference is divergence-free. 

For each $(P, \bfxi) \in \calG \times \frg$, define the preconditioning operator $\calK_{(P, \bfxi)}: T_P \calG \times \frg \to T_P \calG \times \frg$ by
\begin{equation} \label{eq: pre_cond_oper}
    \calK_{(P, \bfxi)} \coloneqq \underbrace{\begin{pmatrix} 0 & T_E L_P \\ -T_P L_{P^{-1}} & -B_{\bfxi} \end{pmatrix}}_{\calJ_{(P, \bfxi)}} - \underbrace{\begin{pmatrix} 0 & 0 \\ 0 & \gamma \operatorname{Id} \end{pmatrix}}_{\calD}, 
\end{equation}
where the operator $B_{\bfxi}: \frg \to \frg$ is defined as:
\begin{equation}\label{eq: pseudo_coadjoint}
    \langle B_{\bfxi} \bfalpha, \bfbeta \rangle = -\langle \bfxi, [\bfalpha, \bfbeta] \rangle, \quad \forall \bfalpha, \bfbeta \in \frg.  
\end{equation}

Since the normalization constant of the posterior does not affect the Riemannian gradient, we define, for notational convenience, $V(P, \bfxi) \coloneqq \log \left( \frac{q(P, \bfxi; t)}{p(P, \bfxi, \bfz)} \right)$. Accordingly, the preconditioned Lie-group kinetic particle drift is
\begin{equation}\label{eq: unsamplified_drift}
    \bar{\phi}(P, \bfxi, t) = \calK(\grad_P V(P, \bfxi, t), \grad_{\bfxi} V(P, \bfxi, t)),
\end{equation}
whose induced variational density evolution is
\begin{equation}\label{eq: preconditioned_wass_gf}
    \frac{\partial q(P, \bfxi; t)}{\partial t} = - \Div_{\calG \times \frg}( q(P, \bfxi; t) \bar{\phi}(P, \bfxi, t)).
\end{equation}
The expression in \eqref{eq: unsamplified_drift} can be simplified by showing that, when applied to $(\grad_P q(P, \bfxi), \grad_{\bfxi} q(P, \bfxi))$, the $\calJ$ component of the preconditioning operator $\calK$ is divergence-free with respect to the product divergence on $\calG \times \frg$.
\begin{theorem}[Divergence Identity]\label{prop: divergence_identity}
    Let $q(P, \bfxi) \in \calP_e$ be the variational density, and consider the $\calJ_{(P, \bfxi)}$ component of $\calK_{(P, \bfxi)}$ defined in \eqref{eq: pre_cond_oper}. Then, the following identity holds:
    \begin{align}
        &\Div_{\calG \times \frg}( \calJ_{(P, \bfxi)}(\grad_P q(P, \bfxi), \grad_{\bfxi} q(P, \bfxi)) ) = 0.
    \end{align}
\end{theorem}
\begin{proof}
    Let $\{ \bfe_i \}$ be an orthonormal basis of $\frg$, and define the left-translated basis vectors by $\bfe^L_i = T_E L_P(\bfe_i)$, which form an orthonormal basis of $T_P \calG$ with respect to $g_P$. In this basis, the operator $B_{\bfxi}$ in \eqref{eq: pseudo_coadjoint} admits a coordinate representation $(B_{\bfxi})_{ij} = \sum_k C^k_{ij} \xi^k$, where $C^k_{ij}$ denotes the structure constants given by $C^k_{ij} = \langle [\bfe_i, \bfe_j], \bfe_k \rangle$. Expanding the product divergence gives 
    \begin{align}
        &\Div_{\calG \times \frg}( \calJ_{(P, \bfxi)}(\grad_P q(P, \bfxi), \grad_{\bfxi} q(P, \bfxi)) ) \notag \\
        &=  \sum_i \bfe_i^L(\partial_{\xi^i} q(P, \bfxi)) + \sum_i \partial_{\xi^i} q(P, \bfxi) \Div_{\calG}(\bfe^L_i) \notag \\
        &- \sum_i \partial_{\xi^i} \bfe_i^L(q(P, \bfxi)) - \sum_{ij} \partial_{\xi^i}\big( (B_{\bfxi})_{ij} \partial_{\xi^j} q(P, \bfxi) \big). \notag
    \end{align}
    By definition of the directional derivative, $\partial_{\xi^i} \bfe_i^L(q(P, \bfxi)) = \bfe_i^L(\partial_{\xi^i} q(P, \bfxi))$. Therefore, it remains to show that
    \begin{equation}
        \sum_{ij} \partial_{\xi^i}\big( (B_{\bfxi})_{ij} \partial_{\xi^j} q(P, \bfxi) \big) = \sum_i \partial_{\xi^i} q(P, \bfxi) \Div_{\calG}(\bfe^L_i).
    \end{equation}
    The left-hand side expands as $\sum_{ij} \partial_{\xi^i}\big( (B_{\bfxi})_{ij} \partial_{\xi^j} q(P, \bfxi) \big) = \sum_{ij} \partial_{\xi^i} (B_{\bfxi})_{ij} \partial_{\xi^j} q(P, \bfxi) + \sum_{ij} (B_{\bfxi})_{ij} \partial_{\xi^i} \partial_{\xi^j} q(P, \bfxi) =\sum_{ij} C^i_{ij} \partial_{\xi^j} q(P, \bfxi)$, 
    where the last equality follows from the skew-symmetry of $B_{\bfxi}$, the symmetry of $\partial_{\xi^i} \partial_{\xi^j} q(P, \bfxi)$, and the identity $\sum_k C^k_{ij} \delta^k_i = C^i_{ij}$. The desired result follows directly from $\Div_{\calG}(\bfe^L_i) = \sum_j \langle [\bfe_j, \bfe_i], \bfe_j \rangle = \sum_j C^j_{ji}$. 
\end{proof}

Our objective is to construct a particle drift whose induced density evolution coincides with \eqref{eq: preconditioned_wass_gf}. Proposition~\ref{prop: divergence_identity} provides the key identity needed to derive such a drift, namely
\begin{align}
    &\phi(P, \bfxi, t) = \begin{pmatrix} T_E L_P(\bfxi) \\ - \gamma \bfxi + T_P L_{P^{-1}}( \grad_P( \log(p(P, \bfz))) ) \end{pmatrix} \notag \\
    &- \begin{pmatrix} 0 \\ B_{\bfxi} \bfxi + \gamma \grad_{\bfxi}(\log(q(P, \bfxi; t))) \end{pmatrix}. \label{eq: precond_wass_drift}
\end{align}
However, the particle drift \eqref{eq: precond_wass_drift} is not tractable in practice, since it requires exact knowledge of the variational density $q(P, \bfxi; t)$ at each time. This difficulty can be avoided by introducing an equivalent stochastic differential equation (SDE) representation of the particle evolution, as stated in the following proposition.

\begin{proposition}[Lie-Group Kinetic Particle Flow]\label{prop: simplified_sde}
    Under Assumption~\ref{assum: compact_group}, there exists an inner product on $\frg$ such that $-\langle [\bfxi_1, \bfxi_2], \bfxi_3 \rangle = \langle \bfxi_2, [\bfxi_1, \bfxi_3] \rangle$, for all $\bfxi_1, \bfxi_2, \bfxi_3 \in \frg$. With respect to this inner product, the particle flow \eqref{prelim: particle_dynamics} with drift \eqref{eq: precond_wass_drift} is equivalently represented by the SDE
    \begin{align}
        \dot{P} &= T_{E}L_{P} (\bfxi) \label{kinetic_flow: lie_group_kinetic_pf} \\
        \d \bfxi &= \big(T_P L_{P^{-1}}( \grad_P(\log(p(P, \bfz))) ) -\gamma \bfxi \big) \d t + \sqrt{2 \gamma} \d \bfw_t. \notag
    \end{align}
\end{proposition}
\begin{proof}
    The existence of such an inner product on $\frg$ follows from \cite{milnor1976curvatures}. We begin by showing that, under this inner product, the geometric correction term $B_{\bfxi} \bfxi$ vanishes:
    \begin{equation}
        \langle B_{\bfxi} \bfxi,  B_{\bfxi} \bfxi \rangle = - \langle \bfxi, [\bfxi,  B_{\bfxi} \bfxi] \rangle = \langle [\bfxi, \bfxi],  B_{\bfxi} \bfxi \rangle = 0. 
    \end{equation}
    The Liouville equation \eqref{prelim: liouville} induced by the particle drift \eqref{eq: precond_wass_drift} coincides with the Vlasov-Fokker-Planck equation, which is the forward Kolmogorov equation corresponding to \eqref{kinetic_flow: lie_group_kinetic_pf}.
\end{proof}
The velocity component $\bfxi$ in \eqref{kinetic_flow: lie_group_kinetic_pf} is an Ornstein-Uhlenbeck process. Let $F(P) = P^{-1}\grad_{P}\log(p(P, \bfz))$. Integrating over a time step $h > 0$ and using the group exponential map for the state update gives the discrete-time particle evolution:
\begin{align}\label{eq: discrete_pf}
    P(k+1) & = P(k) \exp_{\calG}(h \bfxi(k)) \\
    \bfxi(k+1) & = \lambda \bfxi(k) + \bfepsilon_k + \tfrac{1 - \lambda}{\gamma} F(P(k)), 
\end{align}
where $\lambda = \exp(-\gamma h)$ and $\bfepsilon_k \sim \calN(\mathbf{0}, (1 - \lambda^2)I)$. The key steps of the proposed method are summarized in Algorithm~\ref{alg: pf}. We next illustrate the proposed Lie-group kinetic particle flow through an application to orientation estimation.

\begin{algorithm}[t]
\caption{Lie-Group Kinetic Particle Flow}
\label{alg: pf}
\begin{algorithmic}[1]
\small
\Require Particles $\{P_j(0)\}_{j=1}^{M}$, joint density $p(P, \bfz)$, damping parameter $\gamma$, step size $h$, and observation $\tilde{\bfz}$
\Output Particles $\{P_j(N)\}_{j=1}^{M}$ approximating the solution to \eqref{eq: vi_objective}

\State Set $\bfxi_j(0) = \mathbf{0}$ for all $j \in [1, M]$

\For{\text{$k = 0, \cdots, N-1$}}
    \For{each particle pair \text{$(P_j(k), \bfxi_j(k))$}}
    \State $P_j(k+1), \bfxi_j(k+1) \gets $ Evaluate \eqref{eq: discrete_pf} with $p(P, \tilde{\bfz})$ at $(P_j(k), \bfxi_j(k), k)$
    \EndFor
\EndFor

\State \Return $\{P_j(N)\}_{j=1}^{M}$ 
\end{algorithmic}
\end{algorithm}

    \section{Application to Orientation Estimation}
\label{sec: eval}
\begin{figure*}[ht]
    \centering
    
    \begin{subfigure}[t]{0.3\linewidth}
        \centering
        \includegraphics[width=\linewidth]{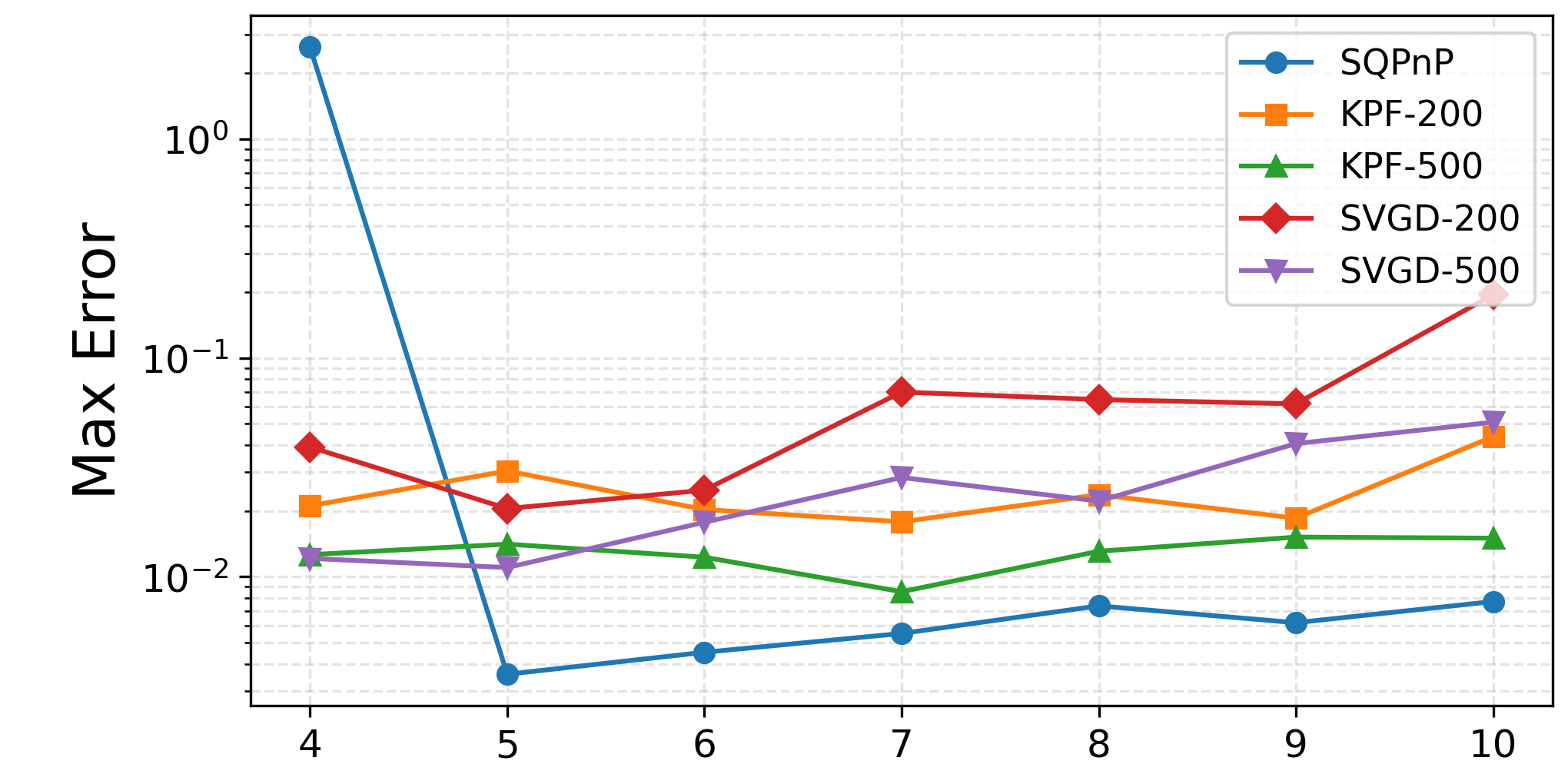}
        \par\vspace{1mm}
        \includegraphics[width=\linewidth]{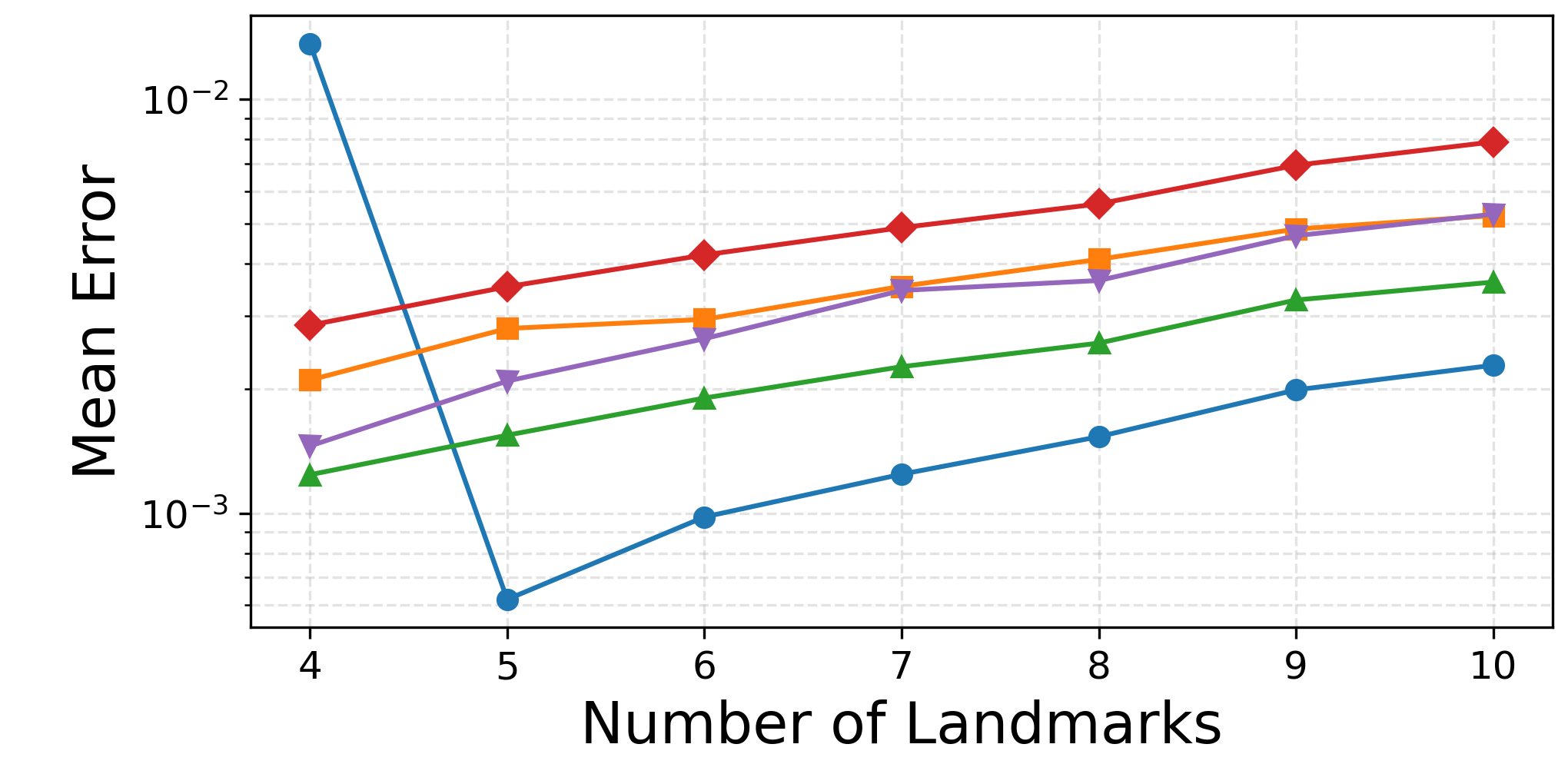}
        \caption{Observation noise level $\sigma=2$}
        \label{fig: noise_2}
    \end{subfigure}
    \hfill
    \begin{subfigure}[t]{0.3\linewidth}
        \centering
        \includegraphics[width=\linewidth]{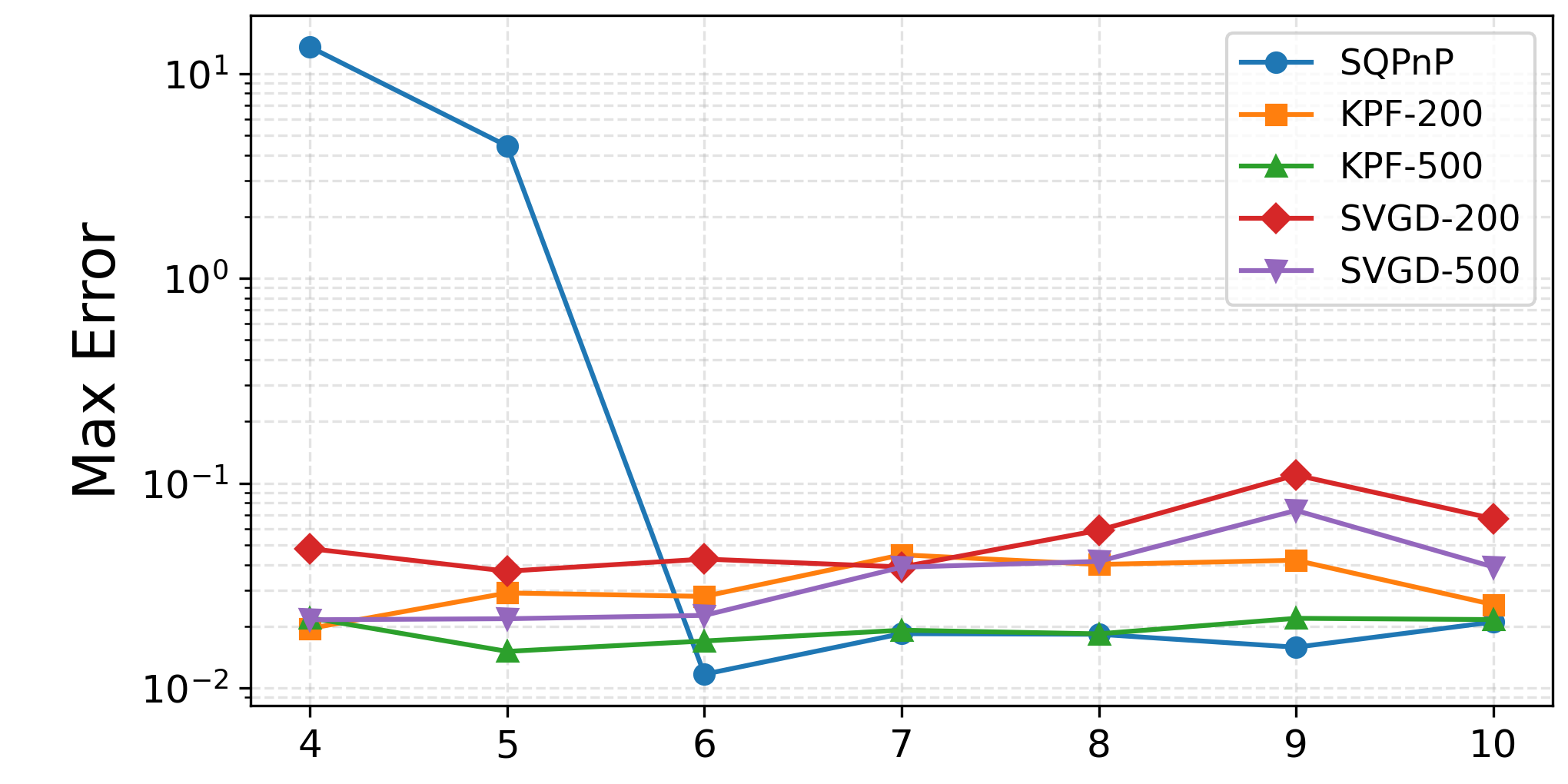}
        \par\vspace{1mm}
        \includegraphics[width=\linewidth]{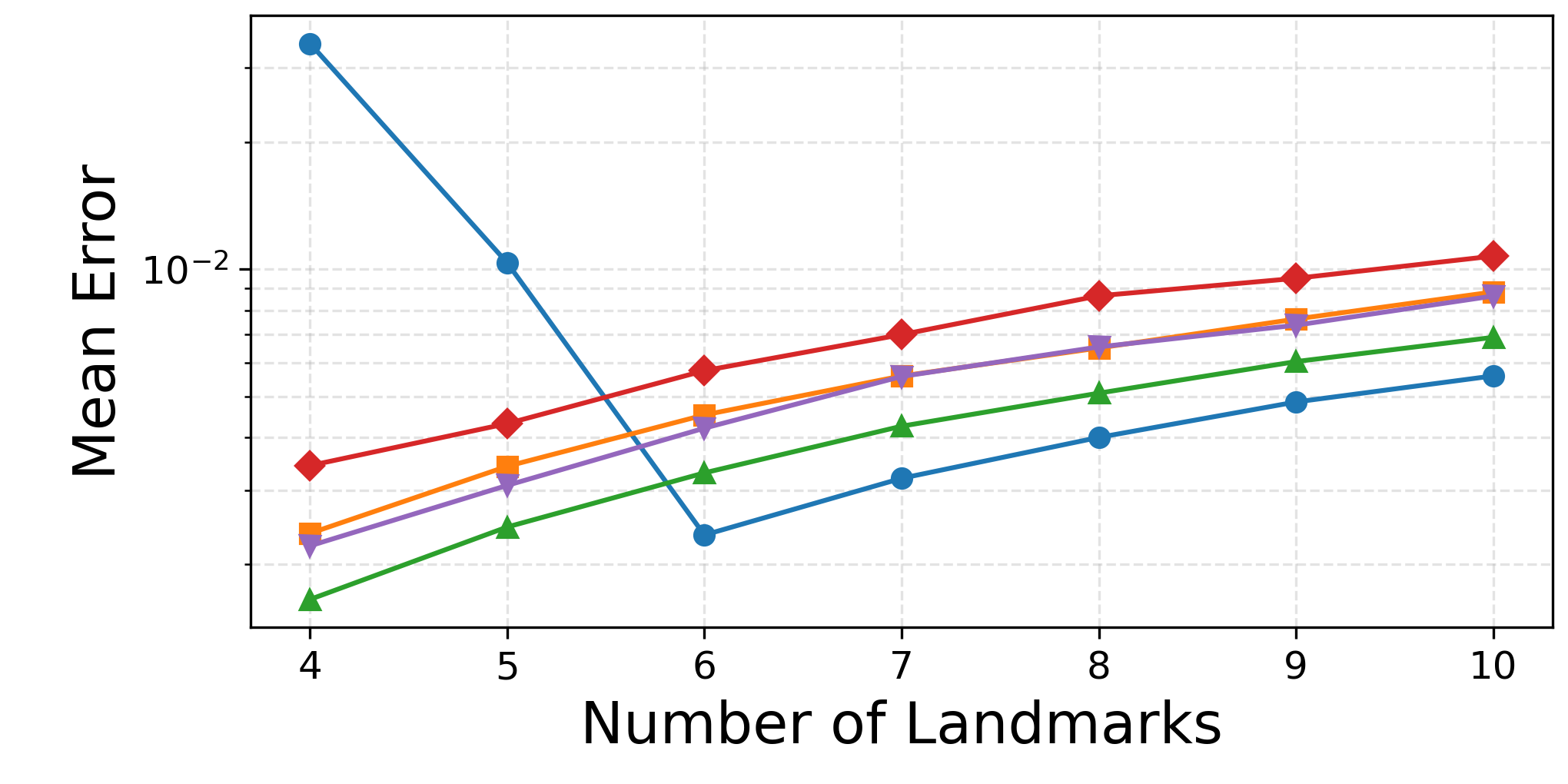}
        \caption{Observation noise level $\sigma=5$}
        \label{fig: noise_5}
    \end{subfigure}
    \hfill
    \begin{subfigure}[t]{0.3\linewidth}
        \centering
        \includegraphics[width=\linewidth]{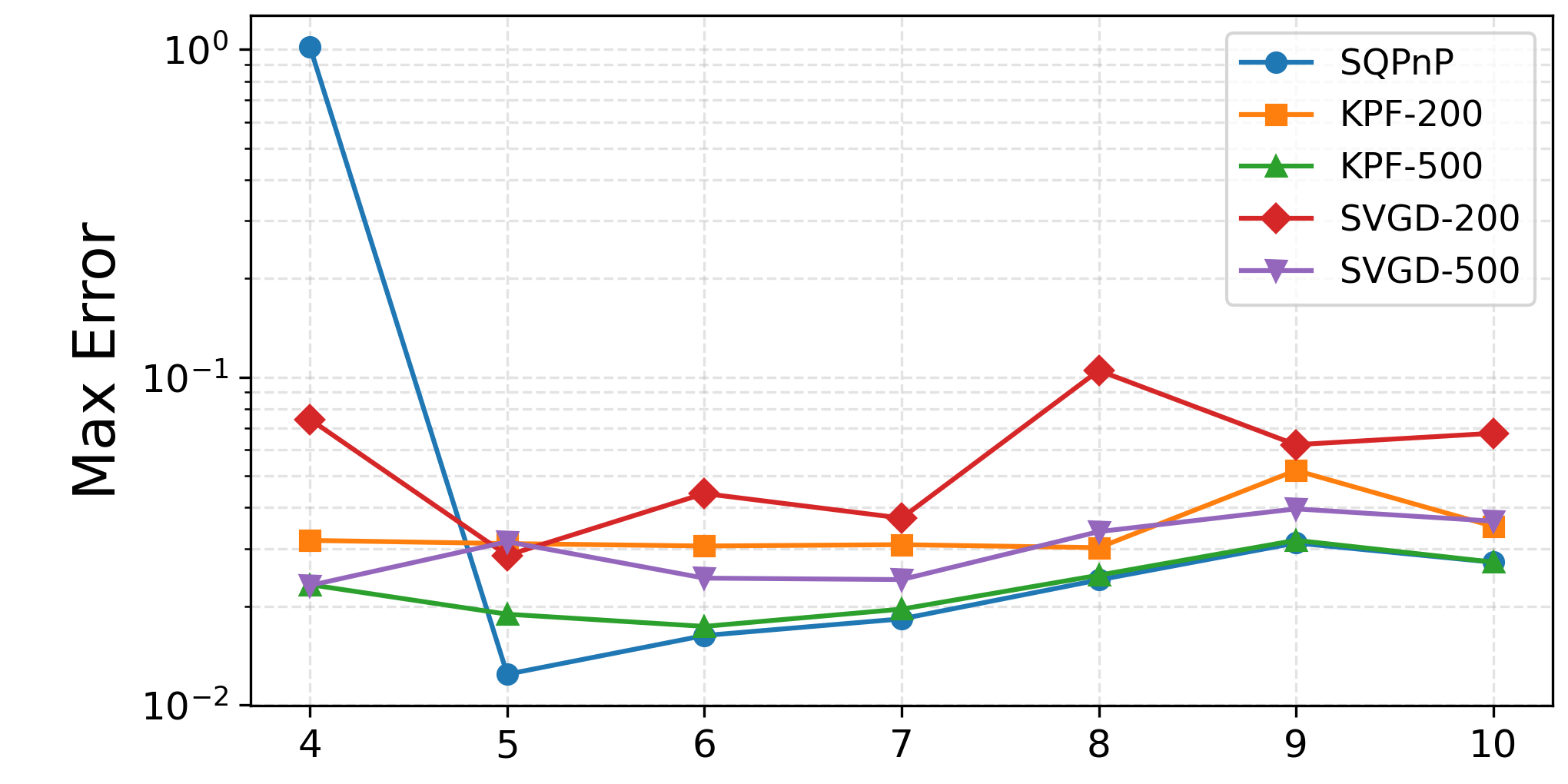}
        \par\vspace{1mm}
        \includegraphics[width=\linewidth]{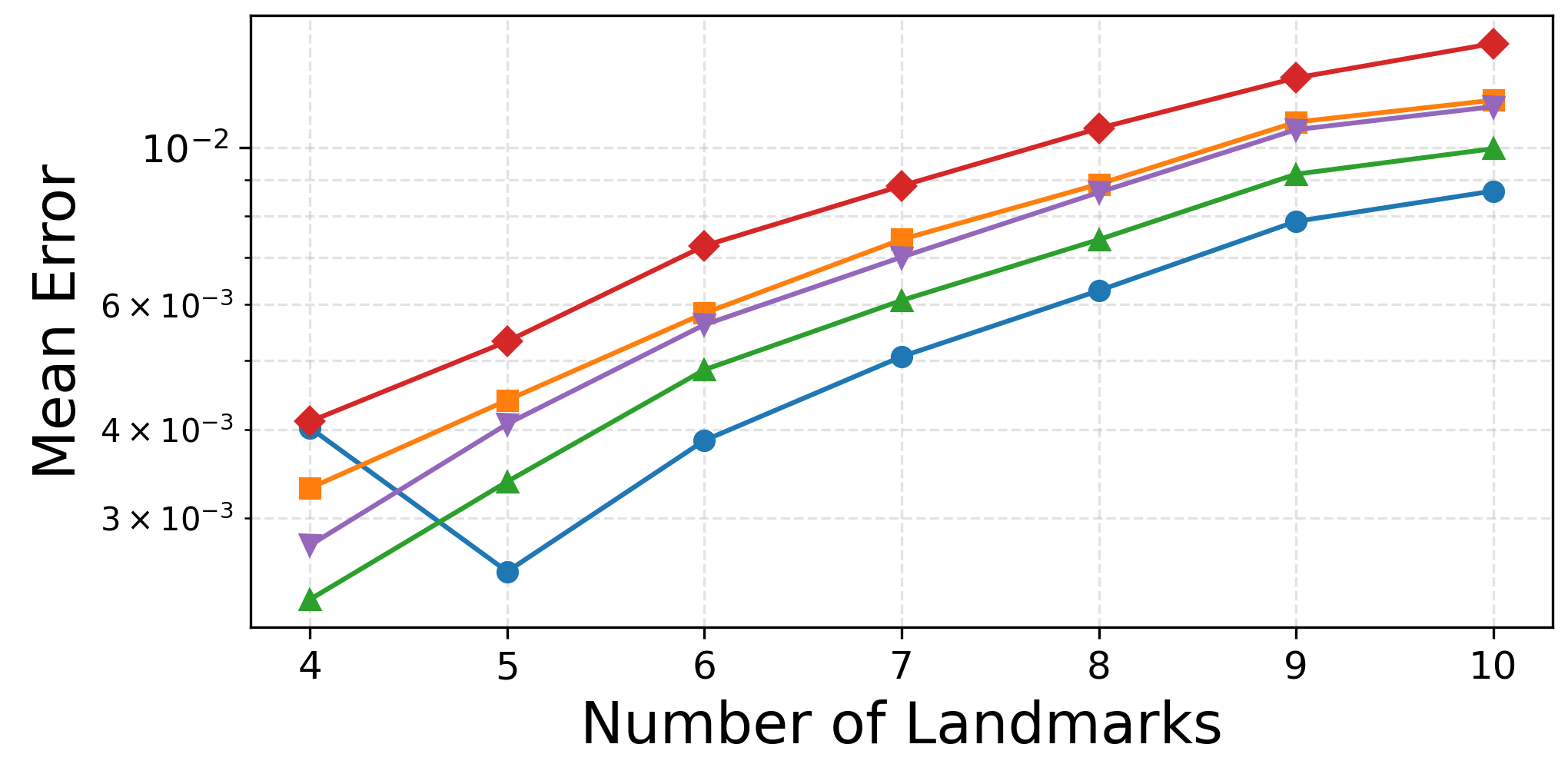}
        \caption{Observation noise level $\sigma=8$}
        \label{fig: noise_8}
    \end{subfigure}

    \par\vspace{2mm}

    \begin{subfigure}[t]{0.3\linewidth}
        \centering
        \includegraphics[width=\linewidth]{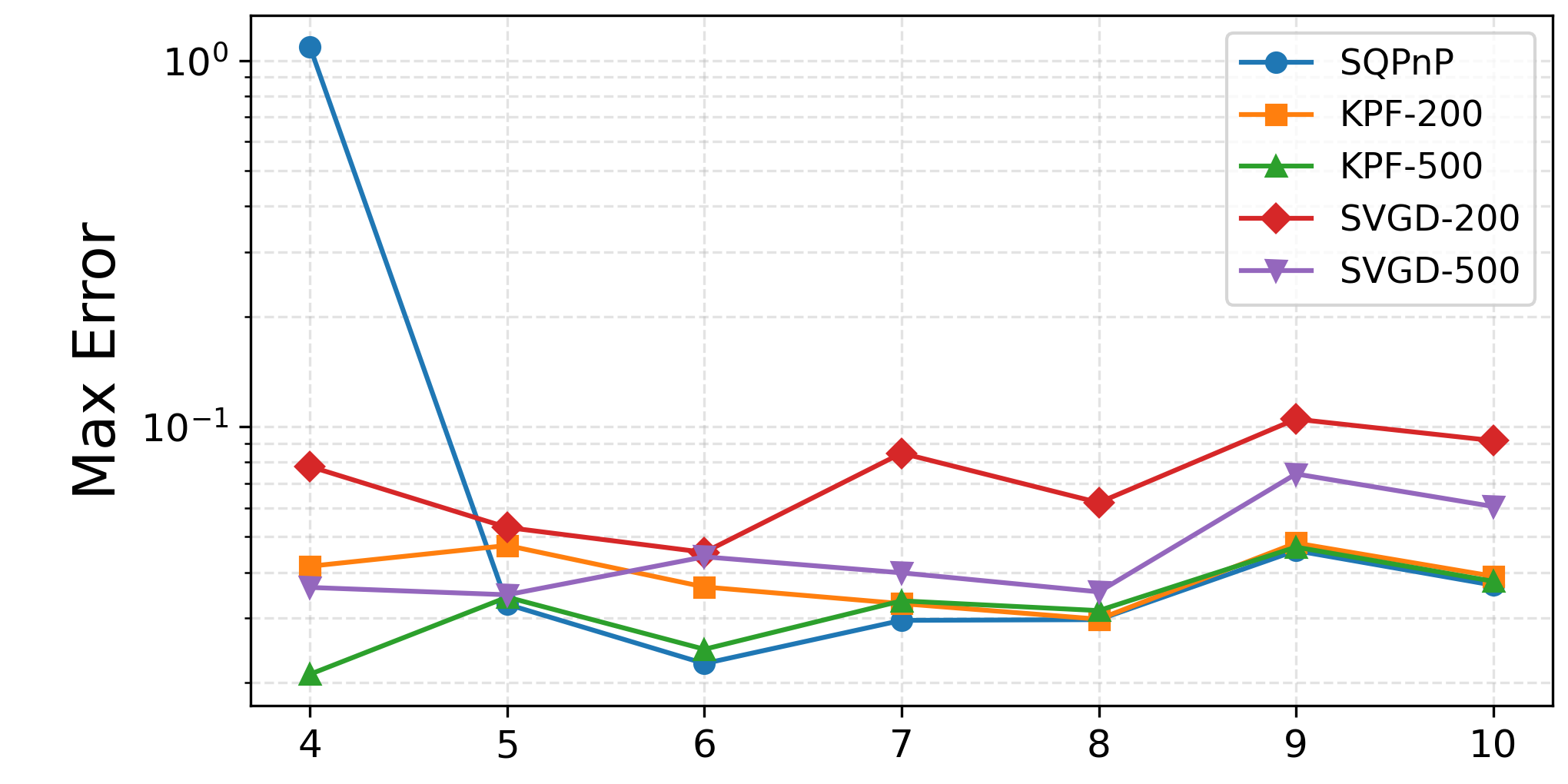}
        \par\vspace{1mm}
        \includegraphics[width=\linewidth]{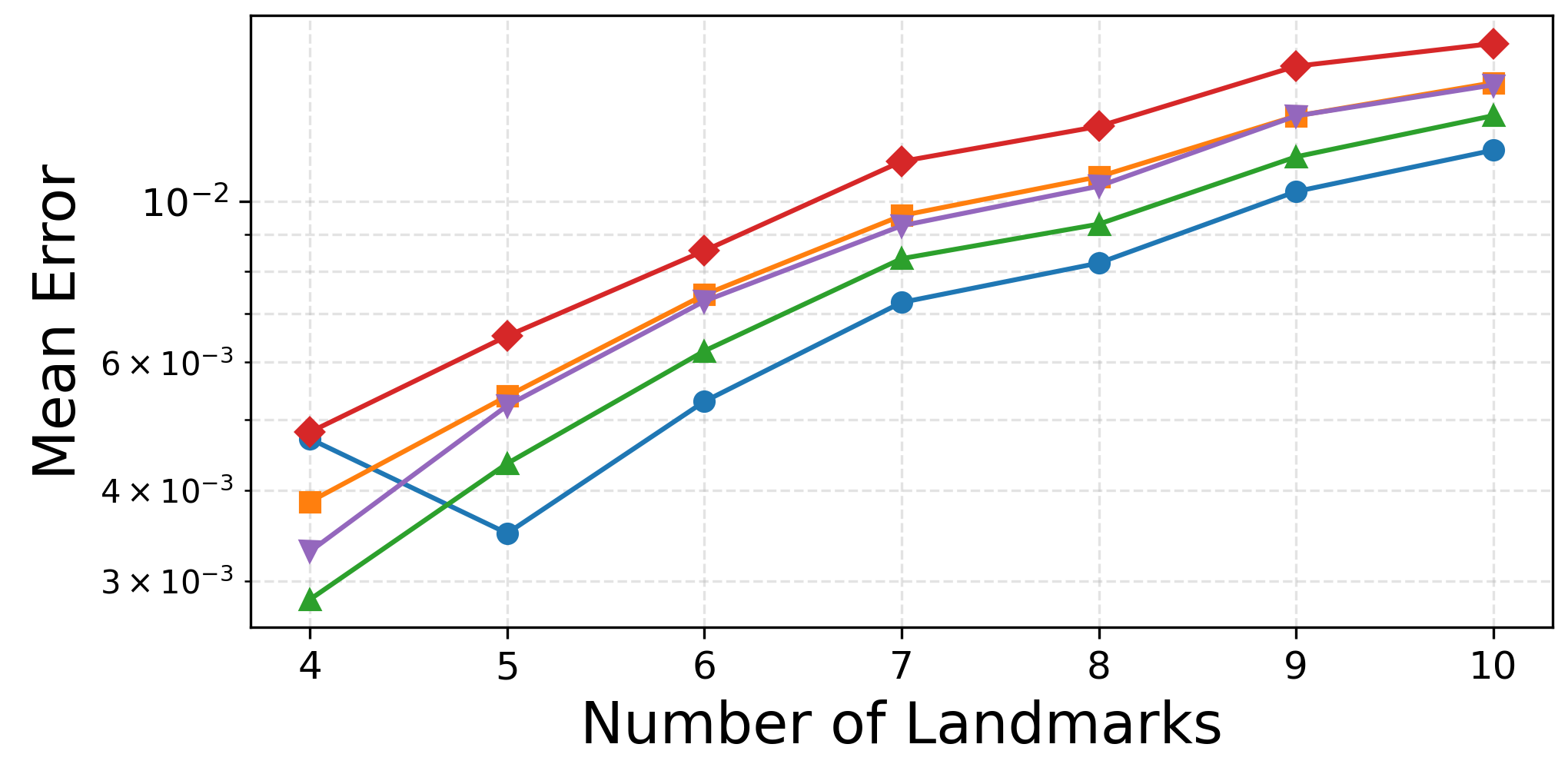}
        \caption{Observation noise level $\sigma=11$}
        \label{fig: noise_11}
    \end{subfigure}
    \hfill
    \begin{subfigure}[t]{0.3\linewidth}
        \centering
        \includegraphics[width=\linewidth]{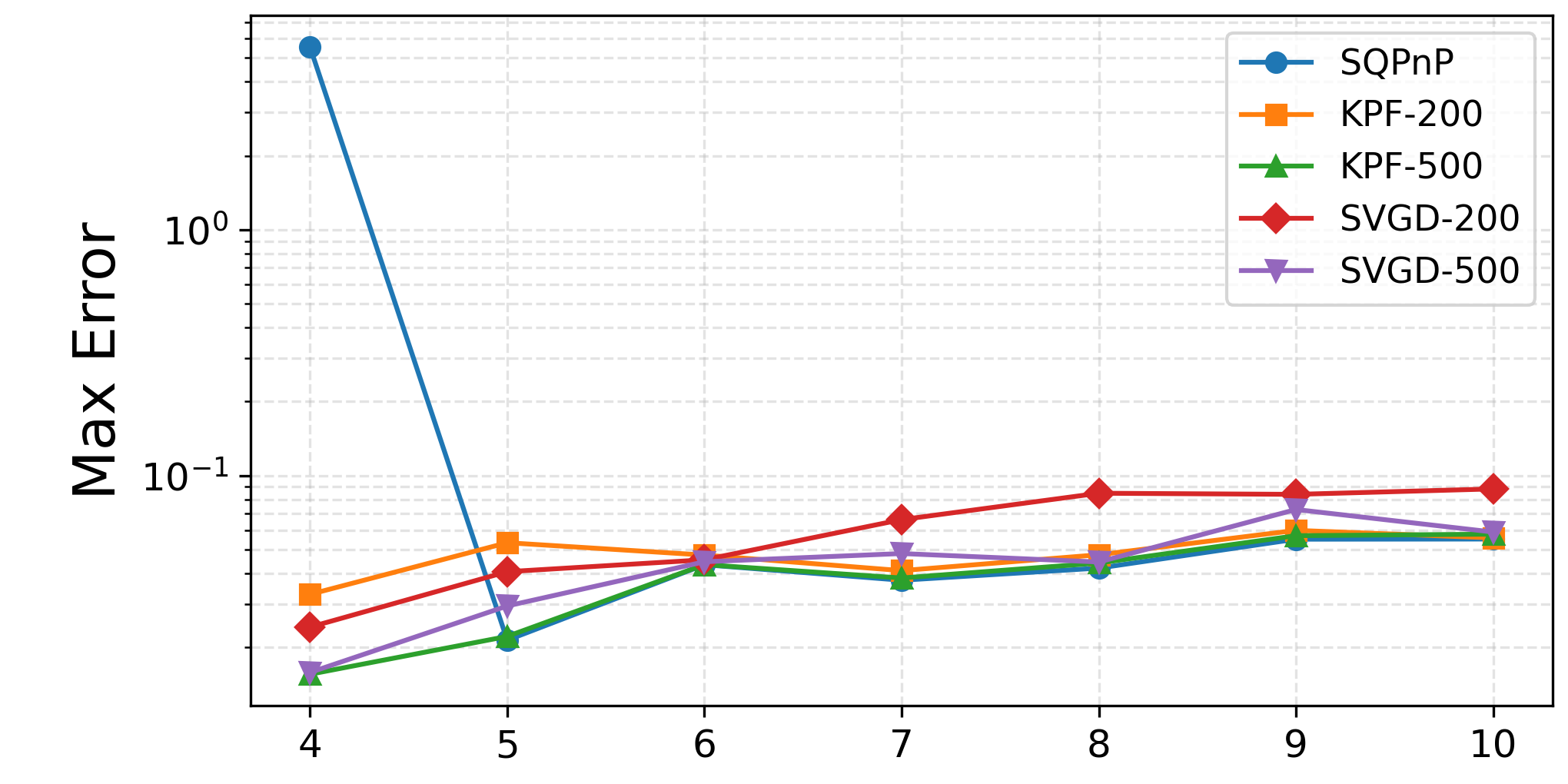}
        \par\vspace{1mm}
        \includegraphics[width=\linewidth]{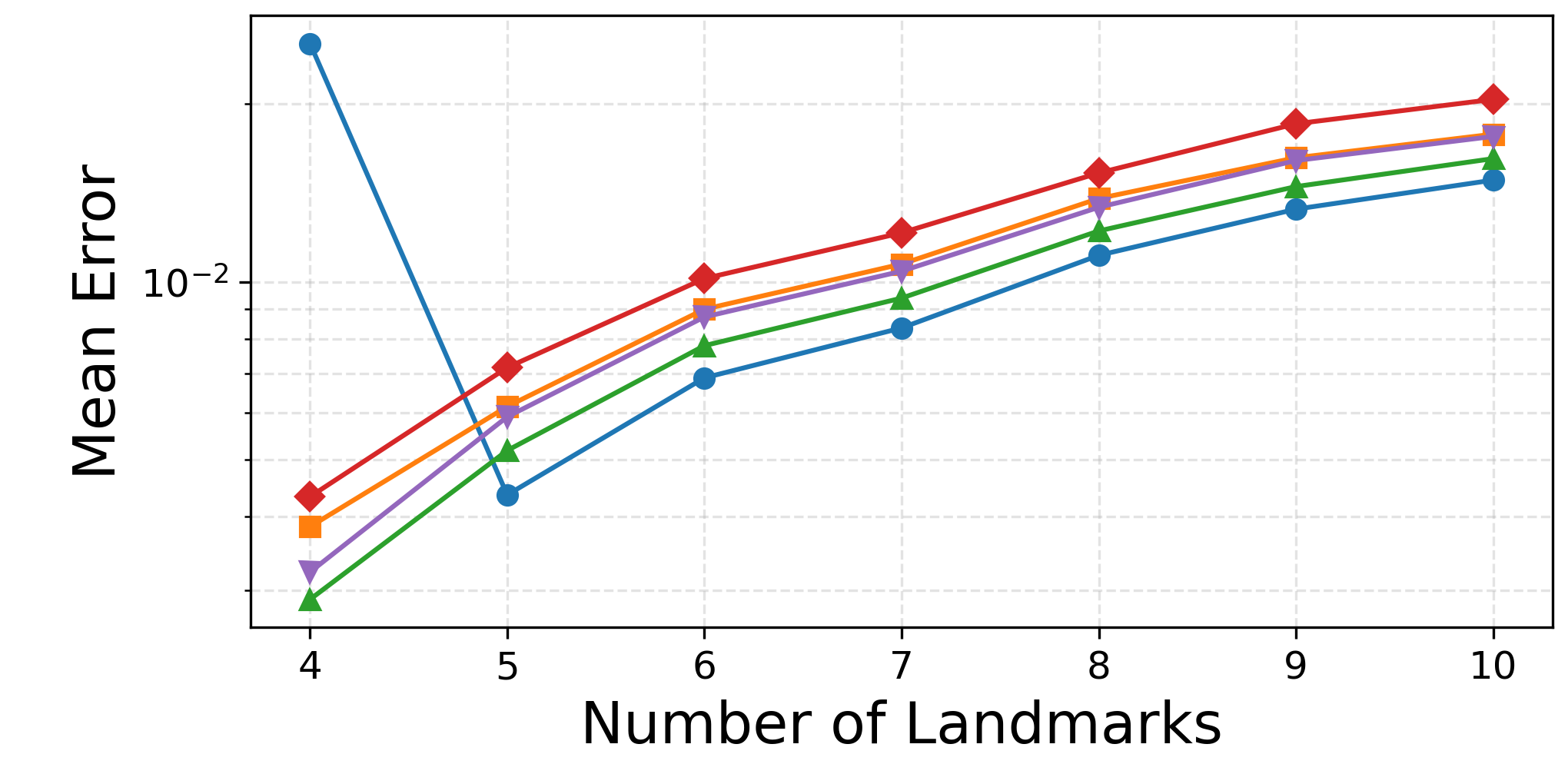}
        \caption{Observation noise level $\sigma=14$}
        \label{fig :noise_14}
    \end{subfigure}
    \hfill
    \begin{subfigure}[t]{0.3\linewidth}
        \centering
        \includegraphics[width=\linewidth]{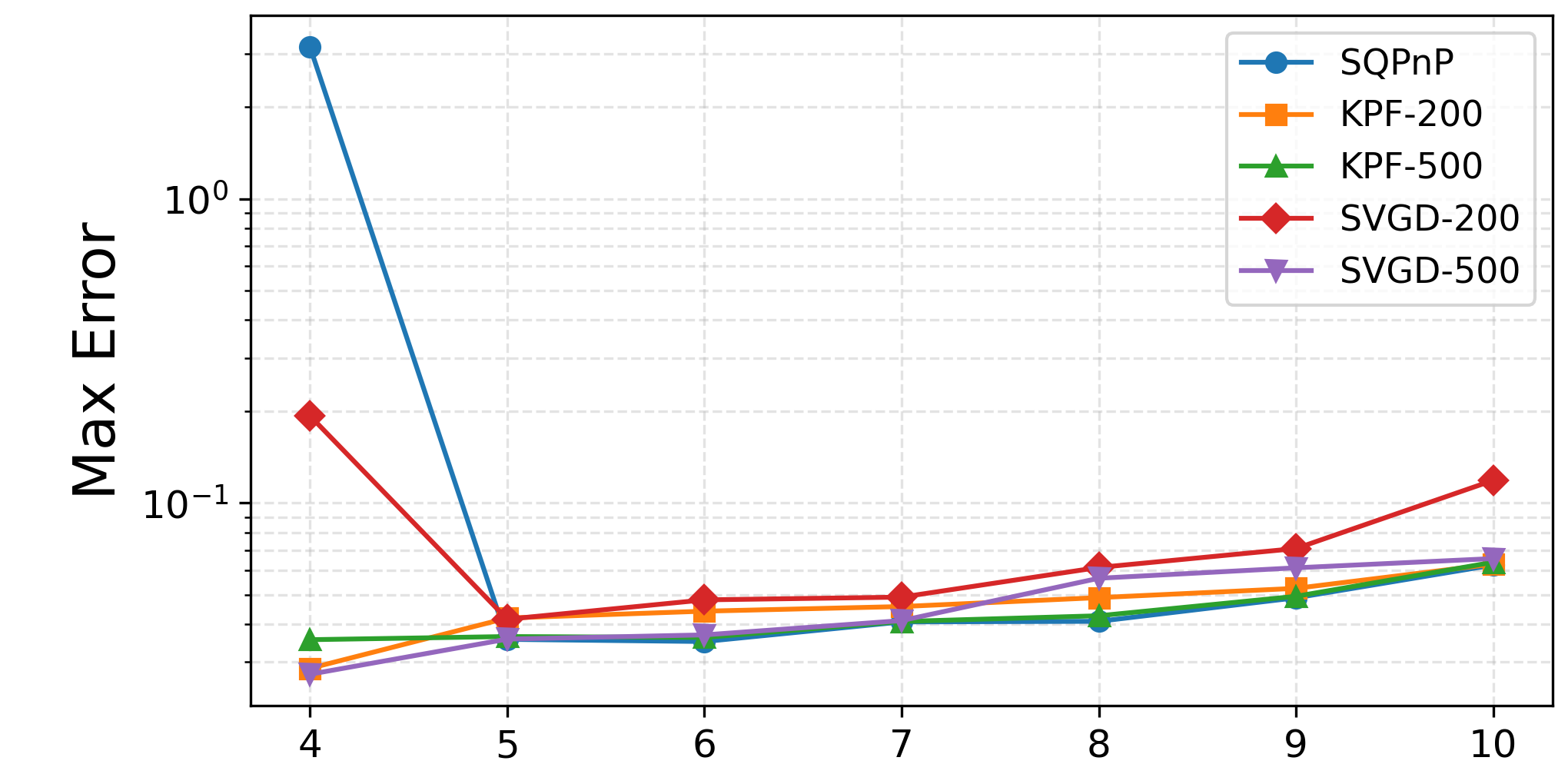}
        \par\vspace{1mm}
        \includegraphics[width=\linewidth]{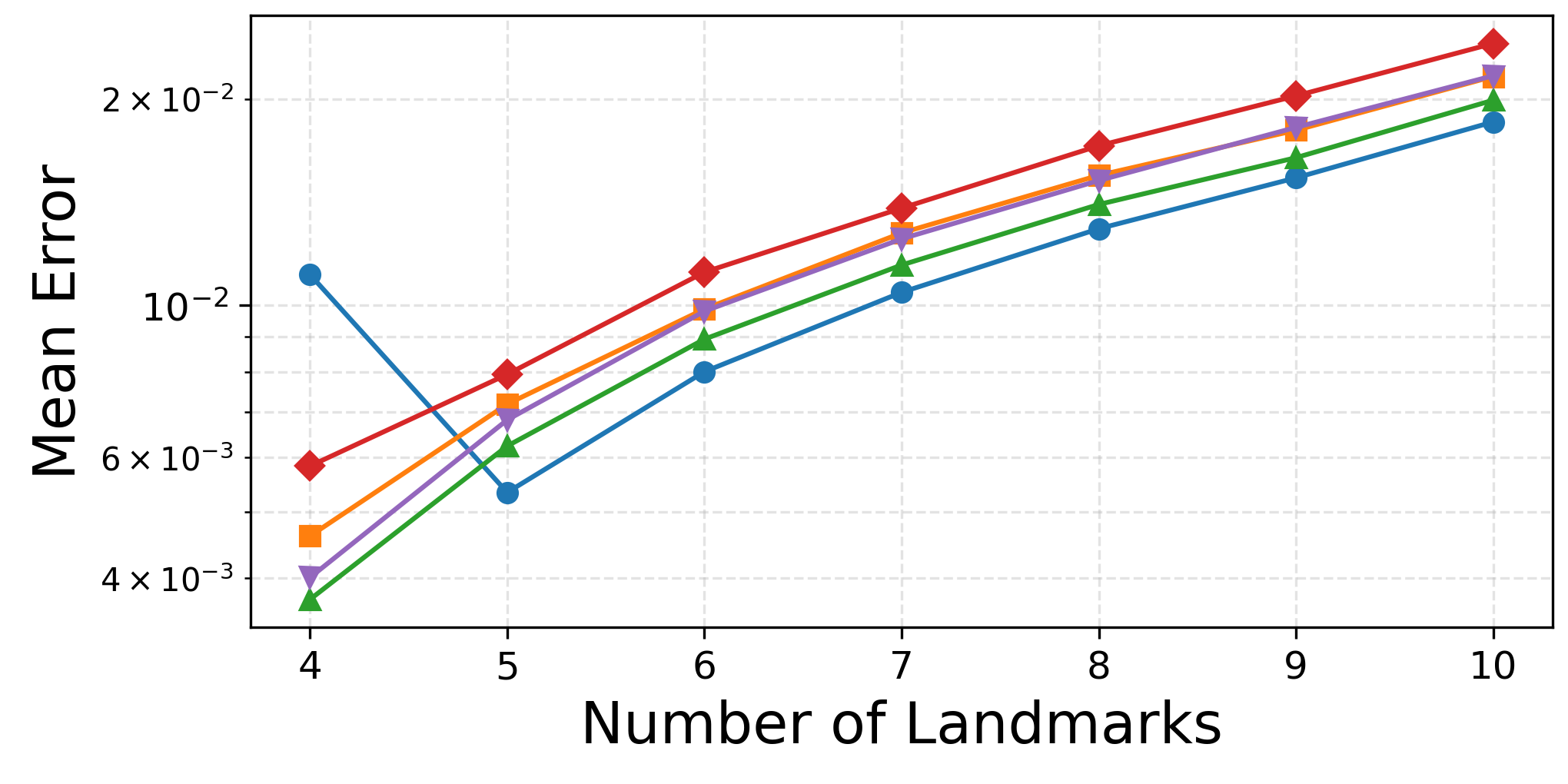}
        \caption{Observation noise level $\sigma=17$}
        \label{fig: noise_17}
    \end{subfigure}

    \caption{Accuracy comparison of the MAP estimates obtained by our Lie-group kinetic particle flow (KPF), SVGD \cite{li2026stein}, and the OpenCV implementation of SQPnP \cite{terzakis2020pnp}. For each test case, the mean and maximum cumulative re-projection errors over $500$ trials are reported. The blue curve with circular markers represents SQPnP. The green and purple curves with upward- and downward-pointing triangular markers represent KPF and SVGD, respectively, using $500$ particles, while the orange and red curves with square and diamond markers represent the corresponding methods using $200$ particles.}
	\label{fig: accuracy_test}
\end{figure*}

The PnP problem seeks to recover the pose of a camera from a set of landmark positions and their corresponding image observations. The pose consists of a Euclidean translation vector and a rotation matrix in the Lie group $\mathrm{SO}(3)$. Using the proposed Lie-group kinetic particle flow preserves the rotation constraints during estimation. The estimation problem is susceptible to ambiguities and local minima, particularly under severe noise or unknown point correspondences. Our method can estimate multi-modal posterior densities in these cases, whereas standard algebraic methods may fail.

We compare against SVGD \cite{li2026stein} and the OpenCV implementation of SQPnP \cite{terzakis2020pnp} using a synthetic dataset with varying numbers of landmarks and measurement noise levels. Multi-modality is assessed by comparing the number of valid solutions produced by the proposed method and the SQPnP method for the PnP problem with unknown data association.

\subsection{PnP with Known Data Association}

The PnP problem can be formulated as follows. Let $\bfm_i \in \bbR^3, i \in \{1, 2, \dots, m \}$  denote a set of landmarks expressed in a fixed world frame, and let $\bfu_i \in \bbR^3$ denote their corresponding camera observations. The camera pose is parameterized by a rotation matrix $R \in \SO(3)$ and a translation vector $\bft \in \bbR^3$, which jointly specify the rigid transformation from the world frame to the camera frame. The geometric consistency of a candidate pose is quantified by the cumulative re-projection error, defined as the sum of squared discrepancies between transformed landmarks and their corresponding camera observations:
\begin{equation}
    \sum_{i = 1}^{m} \left \| \bfe_3^{\top} \big( R \bfm_i + \bft \right) \bfu_i - (R \bfm_i + \bft \big) \|^{2},
\end{equation}
where $\bfe_3^{\top} \left( R \bfm_i + \bft \right)$ extracts the depth of the $i$th landmark in the camera frame with $\bfe_3 = [0, 0, 1]^{\top}$. As shown in \cite{terzakis2020pnp}, the optimal translation $\bft_{opt}$ can be expressed as a linear function of the rotation matrix, i.e., $\bft_{opt} = Z \bfr$, where $Z = - \left( \sum_{i=1}^{m} Q_i \right)^{-1} \left( \sum_{i=1}^{m} Q_iA_i \right)$ and $\bfr = \text{vec}(R)$ denotes the vectorization of the rotation matrix $R$, obtained by stacking its rows. Exploiting this observation, we can express the cumulative re-projection error as
\begin{equation}
    U(R; \calZ) = \bfr^{\top} \Big( \sum_{i=1}^{m} (A_i + Z)^{\top} Q_i (A_i + Z) \Big) \bfr,
\end{equation}
where $A_i = I_3 \otimes \bfm_i^{\top}$, $Q_i = (\bfu_i \bfe_3^{\top} - I)^{\top} (\bfu_i \bfe_3^{\top} - I)$, and $\calZ = \{ (\bfm_i, \bfu_i) \}_{i = 1}^{m}$. The cumulative re-projection error defines the negative log-likelihood of measurements $\calZ$, giving
\begin{equation}
    p(\calZ | R) \propto \exp \Big( - \frac{1}{2} U(R; \calZ) \Big).
\end{equation}
Given a prior density $p(R)$ over the rotation matrix $R$, the posterior density of $R$ conditioned on $\calZ$ is determined by 
%
\begin{equation}
    p(R | \calZ) \propto p(\calZ | R) p(R).
\end{equation}
In our evaluations, we choose the uniform prior on $\SO(3)$. Notably, the Frobenius inner product on $\so(3)$ satisfies the condition in Proposition~\ref{prop: simplified_sde}.

The proposed Lie-group kinetic particle flow has been evaluated on a synthetic dataset containing varying numbers of landmarks and different levels of measurement noise. To generate the synthetic data, we first sample $m$ image-plane projections $\{ \tilde{\bfu}_i \}_{i=1}^{m}$ uniformly on an image plane of size $1242 \times 376$. The depth $d_i$ associated with the $i$th image-plane projection is sampled uniformly from the range $[2, 10]$. The ground-truth camera pose is obtained by generating a Lie algebra element and a translation vector from a zero-mean Gaussian distribution with identity covariance, i.e., $\bfxi, \bft \sim \calN(\mathbf{0}, I)$. The Lie algebra element is then mapped to $\SO(3)$ using the exponential map $R = \exp_{\calG}(\bfxi)$. The $i$th landmark is thereby generated as $\bfm_i = R^{\top} (d_i \tilde{\bfu}_i - \bft)$. As a final step, each image-plane projection is corrupted by additive Gaussian noise with zero mean and covariance $\sigma I$: $\bfu_i = \tilde{\bfu}_i + \bfnu$ where $\bfnu \sim \calN(\mathbf{0}, \sigma I)$. We initialize the Lie-group kinetic particle flow with particles $\{R_i(0)\}_{i=1}^{500}$ drawn from the prior density. With four landmarks and zero observation noise, the proposed flow captures multiple posterior modes, including that corresponding to the ground-truth camera rotation, as shown in Fig.~\ref{fig: pf_demo}.

Accuracy is evaluated by comparing maximum a posteriori (MAP) estimates from our Lie-group kinetic particle flow with those from SVGD \cite{li2026stein} and SQPnP \cite{terzakis2020pnp} for $m \in \{4, ..., 10\}$ landmarks and noise levels $\sigma \in \{2, 5, 8, 11, 14, 17\}$. To obtain the MAP estimates, we first construct an admissible particle set $\calR$ by preserving particles that satisfy the positive projection depth constraint, i.e., $\calR \coloneqq \{ R_i: \bfe_3^{\top}(R_i \bfm_j + Z\bfr_i) > 0, \forall j \in \{1, ..., m\} \}$. Then, $K$ clusters $\{ \calC_k \}_{k=1}^{K}$ are generated from the admissible particle set $\calR$ using the density-based spatial clustering of applications with noise (DBSCAN) algorithm \cite{ester1996density}. The cluster mean $\bar{R}_{k}$ for each cluster is subsequently obtained using the Kabsch algorithm \cite{barfoot2017state}. The MAP estimate $R_{MAP}$ is selected as the cluster mean with the highest posterior probability, i.e., $R_{MAP} = \argmax_{\{\bar{R}_{k}\}_{k=1}^{K}} p(\bar{R}_{k}|\calZ)$.

As SQPnP \cite{terzakis2020pnp} is a globally optimal algebraic solver, our goal is not to outperform it in accuracy but to show that the MAP estimates extracted from the particle ensemble achieve comparable performance. Fig.~\ref{fig: accuracy_test} shows that SQPnP degrades markedly under observation noise in near-minimal configurations with $m=4$ landmarks, whereas the proposed method remains stable across all test cases for both particle counts and yields slightly lower errors than SVGD \cite{li2026stein}. Table~\ref{tab: runtime} shows that our method is slower than the highly optimized SQPnP but faster than SVGD.

We noticed that a single choice of $h$ and $\gamma$ may not provide consistent performance across all test cases. As a practical guideline, these parameters should be selected such that, during initialization, the magnitude of $\tfrac{1-\lambda}{\gamma}F(P(k))$ in \eqref{eq: discrete_pf} dominates $\sqrt{3(1-\lambda^2)}$.

We have shown that the MAP estimates produced by the proposed method achieve accuracy comparable to that of SQPnP \cite{terzakis2020pnp}, we next assess the benefit of the multimodal representation provided by the particle ensemble, as illustrated in Fig.~\ref{fig: pf_demo}, by considering the more challenging PnP problem with unknown data association.

\subsection{PnP with Unknown Data Association}

\begin{figure*}[ht]
    \centering
    \subcaptionbox{Camera pose estimated using Lie-group kinetic particle flow \label{fig: cam_pose_da}}{\includegraphics[width=0.48\linewidth]{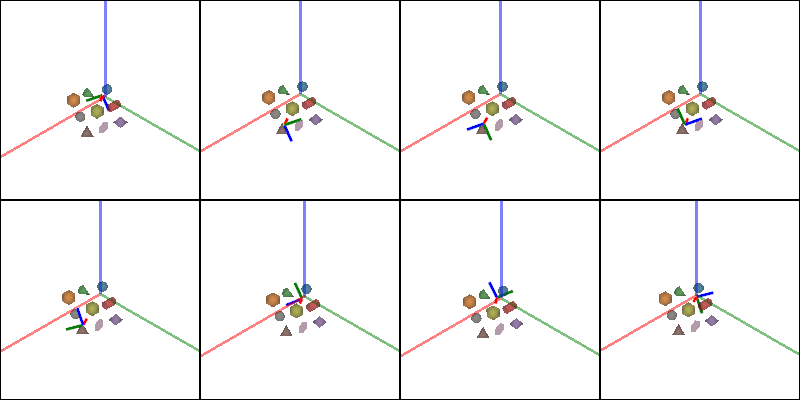}}%
    \hfill%
    \subcaptionbox{Image projection using Lie-group kinetic particle flow \label{fig: proj_da}}{\includegraphics[width=0.48\linewidth]{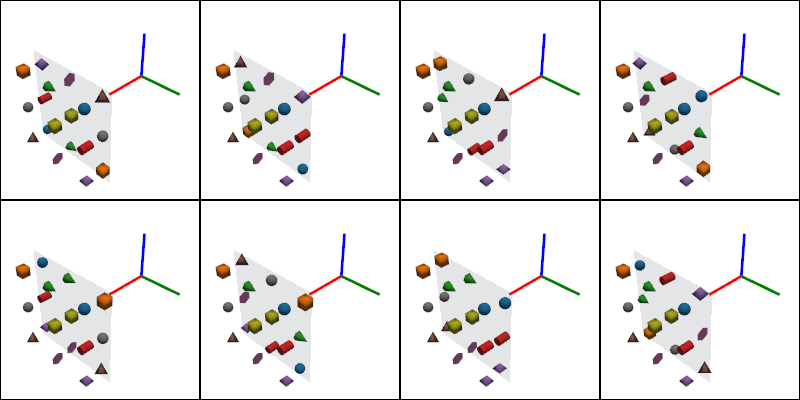}}%
    \vspace{1mm}
    \subcaptionbox{Camera pose estimated using SQPnP \cite{terzakis2020pnp} \label{fig: cam_pose_cv}}{\includegraphics[width=0.48\linewidth]{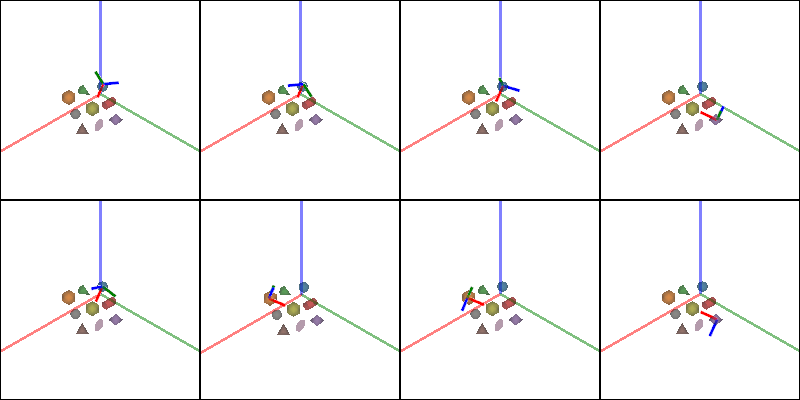}}%
    \hfill%
    \subcaptionbox{Image projection using SQPnP \cite{terzakis2020pnp} \label{fig: proj_cv}}{\includegraphics[width=0.48\linewidth]{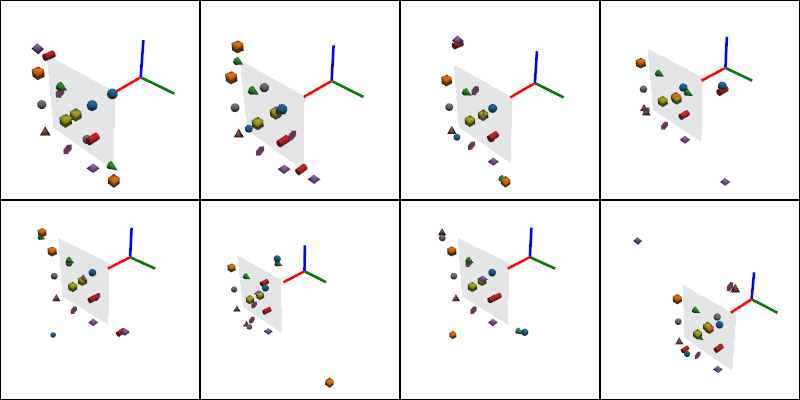}}%
    \caption{Results for the PnP problem with unknown data association obtained using our Lie-group kinetic particle flow method and OpenCV's implementation of SQPnP \cite{terzakis2020pnp}. The left column illustrates the camera pose in the world frame. The world-frame axes are shown as transparent axis markers, while landmarks are represented by markers with different shapes. The right column shows the image-plane projections corresponding to the camera pose depicted on the left. Markers above the plane indicate the ground-truth projections, whereas markers on the plane represent the projections obtained from the estimated pose and data association.}
	\label{fig: data_association_test}
\end{figure*}

The PnP problem with unknown data association arises when the correspondences between the landmarks $\bfm_i$ and the camera observations $\bfu_j$ are unknown. The unknown correspondences are modeled
by a double-stochastic data association matrix $S$, whose entries $S_{ij}$ denote the probability of associating landmark $\bfm_j$ with observation $\bfu_i$, such that:
\begin{equation}
    S \in \calS \coloneqq \{  A_{ij} \in [0, 1]: A \mathbf{1} = \mathbf{1}, A^{\top} \mathbf{1} = \mathbf{1} \},
\end{equation}
where $\mathbf{1}$ denotes the vectors of all ones.

Under this construction, the cumulative re-projection error is $\sum_{i, j = 1}^{m} S_{ij} \left \| \bfe_3^{\top} \left( R \bfm_j + \bft \right) \bfu_i - (R \bfm_j + \bft \right) \|^{2}$. By constructing $Z_S = - \left( \sum_{i=1}^{m} Q_i \right)^{-1} ( \sum_{i, j=1}^{m} S_{ij}Q_iA_j)$, the optimal translation is $\bft_{opt} = Z_S \bfr$. Substituting $\bft$ with $\bft_{opt}$ gives
\begin{equation}
    U(R, S; \calZ) = \bfr^{\top} \Big( \sum_{i, j=1}^{m} S_{ij} (A_j + Z_S)^{\top} Q_i (A_j + Z_S) \Big) \bfr.
\end{equation}
Next, our objective is to associate each rotation with the data association matrix that best explains the observations. This allows the cumulative re-projection error under unknown data association to be expressed solely as a function of the rotation matrix, enabling the proposed Lie-group kinetic particle flow to be applied directly. However, it is important to note that $U(R, S; \calZ)$ is quadratic in the data association matrix, for which efficient exact optimization algorithms are generally not available. To address this difficulty, we utilize the Frank-Wolfe algorithm \cite{wolf1956cgd}, which replaces the quadratic objective with a sequence of linearized subproblems that can be solved efficiently. The data association matrix is updated as
\begin{equation}
    S(k+1) = (1 - \alpha) S(k) + \alpha \delta S(k), \quad \alpha \in [0, 1], 
\end{equation}
where the descent direction $\delta S(k)$ is obtained by solving: 
%
\begin{equation}
    \delta S(k) = \argmin_{S \in \calS} \, \, \tr(S^{\top} \nabla_S U(R, S(k); \calZ)). 
\end{equation}
The linearized subproblem is solved using the Hungarian algorithm \cite{kuhn1955hungarian}, implemented in the open-source PyGMTools library. To handle unknown associations, each particle $R_i$ is paired with a data association matrix $S_i$, whose Frank-Wolfe update is coupled with the Lie-group particle flow update. The initial particles $\{R_i(0)\}_{i=1}^{500}$ are drawn from the prior density. For comparison, we use an alternating optimization scheme based on the SQPnP method \cite{terzakis2020pnp}, where pose estimation and data association are updated alternately. For a fair comparison, the SQPnP alternating solver is initialized with the optimal data association corresponding to the initial rotation used by our flow method.

To demonstrate the benefit of maintaining a multimodal posterior, we consider a symmetric PnP configuration with unknown data association. The image-plane projections $\{ \tilde{\bfu}_i \}_{i=1}^{9}$ form a square of edge length $4$ centered at the image plane origin, with fixed projection length $5$ and zero observation noise (first column of Fig.~\ref{fig: data_association_test}). This symmetry produces multiple valid pose hypotheses in the posterior. 

The results obtained using our Lie-group kinetic particle flow are shown in the first row of Fig.~\ref{fig: data_association_test}, where all eight possible solutions for this setup are recovered, as illustrated in Fig.~\ref{fig: cam_pose_da}. The accuracy of these solutions is evaluated by the corresponding re-projection results in Fig.~\ref{fig: proj_da}. For each solution, the re-projected landmarks form a square matching the ground-truth projections and align with them, while aligned markers may have different shapes because the association is unknown. In contrast, the SQPnP re-projections \cite{terzakis2020pnp} in Fig.~\ref{fig: proj_cv} do not form the ground-truth square and are poorly aligned, indicating inaccurate pose and data association estimates. Optimizing a separate data association matrix for each particle incurs substantial computational cost for both the proposed method and SQPnP (Table~\ref{tab: runtime}). Future work will consider neural-network-based association to reduce the computational cost.

\begin{table}[t]
    \centering
    \caption{Runtime comparison of our Lie-group kinetic particle flow (KPF) and the OpenCV implementation of SQPnP \cite{terzakis2020pnp} under known and unknown data association (DA), and SVGD \cite{li2026stein} under known DA. The reported times are averaged over $100$ runs.}
    \label{tab: runtime}
    \begin{tabular}{@{}cccccc@{}}
        \toprule
        \multirow{3}{*}[-2ex]{\shortstack{No. of\\particles}}
        & \multicolumn{5}{c}{Average run time (s)} \\
        \cmidrule(lr){2-6}
        & \multicolumn{2}{c}{KPF (ours)}
        & \multicolumn{2}{c}{SQPnP}
        & \multirow{2}{*}[-1ex]{SVGD} \\
        \cmidrule(lr){2-3}
        \cmidrule(lr){4-5}
        & \shortstack{Known\\DA} & \shortstack{Unknown\\DA} & \shortstack{Known\\DA} & \shortstack{Unknown\\DA} \\
        \midrule
        200 & 0.14 & 0.45 & \multirow{2}{*}{$8\times10^{-5}$} & 0.14 & 0.30 \\
        500 & 0.15 & 0.75 & & 0.39 & 0.50\\
        \bottomrule
    \end{tabular}
\end{table}

\section{Conclusion}

We developed a VI formulation of the Lie-group kinetic particle flow. By constructing the target density as the joint density of the posterior and a standard isotropic Gaussian on the velocity, and introducing a preconditioning operator, we established that this flow arises as a preconditioned Wasserstein particle flow. Applied to the PnP problem, our method outperforms SVGD and achieves accuracy comparable to SQPnP under known data associations and successfully captures the multimodal posteriors induced by unknown associations. Future work will extend this formulation to non-compact groups, such as the special Euclidean group.

    \bibliographystyle{cls/IEEEtran}
	\bibliography{ref/particle_pnp.bib}

@inproceedings{terzakis2020pnp,
author={Terzakis, George and Lourakis, Manolis},
title={A Consistently Fast and Globally Optimal Solution to the Perspective-n-Point Problem},
booktitle={Proceedings of European Conference on Computer Vision (ECCV)},
year={2020},
publisher={Springer International Publishing},
address={Cham},
pages={478--494},
}

@Article{	  liu2016stein,
  title		= {{S}tein Variational Gradient Descent: A General Purpose
		  {B}ayesian Inference Algorithm},
  author	= {Liu, Qiang and Wang, Dilin},
  journal	= {{Advances in Neural Information Processing Systems}},
  volume	= {29},
  year		= {2016}
}

@InProceedings{	  geffner2023langevin,
  title		= {{L}angevin Diffusion Variational Inference},
  author	= {Geffner, Tomas and Domke, Justin},
  booktitle	= {International Conference on Artificial Intelligence and Statistics},
  pages		= {576--593},
  year		= {2023}
}

@article{yi2025variational,
  title={Variational Formulation of the Particle Flow Particle Filter},
  author={Yi, Yinzhuang and Cort{\'e}s, Jorge and Atanasov, Nikolay},
  journal={arXiv preprint arXiv:2505.04007},
  year={2025}
}

@article{li2026stein,
  title={Stein Variational Ergodic Surface Coverage with {SE}(3) Constraints},
  author={Li, Jiayun and Jin, Yufeng and Teng, Sangli and Gong, Dejian and Chalvatzaki, Georgia},
  journal={arXiv preprint arXiv:2603.09458},
  year={2026}
}

@InProceedings{kong2024convergence,
  title = 	 {Convergence of Kinetic {L}angevin {M}onte {C}arlo on {L}ie groups},
  author =       {Kong, Lingkai and Tao, Molei},
  booktitle = 	 {Proceedings of Thirty Seventh Conference on Learning Theory},
  pages = 	 {3011--3063},
  year = 	 {2024},
  volume = 	 {247},
  series = 	 {Proceedings of Machine Learning Research},
  publisher =    {PMLR},
}

@Book{		  bishop2006pattern,
  title		= {Pattern Recognition and Machine Learning},
  author	= {Bishop, Christopher M},
  year		= {2006},
  publisher	= {Springer}
}

@InProceedings{lee2019space,
author = {Taeyoung Lee},
title = {Spacecraft Attitude Estimation with a Single Magnetometer Using Matrix {F}isher Distributions on {SO}(3)},
booktitle = {AIAA Scitech Forum},
chapter = {},
pages = {},
doi = {10.2514/6.2019-1173},
year={2019},
}

@article{jordan1998fokker,
author = {Jordan, Richard and Kinderlehrer, David and Otto, Felix},
title = {The Variational Formulation of the {F}okker-{P}lanck Equation},
journal = {{SIAM} {J}ournal on {M}athematical {A}nalysis},
volume = {29},
number = {1},
pages = {1-17},
year = {1998},
}

@book{applebaum2014probability,
  title={Probability on Compact {L}ie Groups},
  author={Applebaum, David},
  year={2014},
  publisher={Springer Cham}
}

@article{kuhn1955hungarian,
author = {Kuhn, H. W.},
title = {The {H}ungarian Method for the Assignment Problem},
journal = {Naval Research Logistics Quarterly},
volume = {2},
number = {1-2},
pages = {83-97},
year = {1955}
}

@article{wolf1956cgd,
author = {Frank, Marguerite and Wolfe, Philip},
title = {An Algorithm for Quadratic Programming},
journal = {Naval Research Logistics Quarterly},
volume = {3},
number = {1-2},
pages = {95-110},
year = {1956}
}

@article{urban2016mlpnp,
AUTHOR = {Urban, S. and Leitloff, J. and Hinz, S.},
TITLE = {MLPnP - A Real-Time Maximum Likelihood Solution To the
Perspective-n-Point Problem},
JOURNAL = {ISPRS Annals of the Photogrammetry, Remote Sensing and Spatial Information Sciences},
VOLUME = {III-3},
YEAR = {2016},
PAGES = {131--138},
}

@Article{	  khan2023bayesian,
  title		= {The {B}ayesian Learning Rule},
  author	= {Mohammad Emtiyaz Khan and H{\aa}vard Rue},
  journal	= {{J}ournal of {M}achine {L}earning {R}esearch},
  volume	= {24},
  number	= {281},
  pages		= {1--46},
  year		= {2023}
}

@book{barfoot2017state,
author = {Barfoot, Timothy D.},
title = {State Estimation for Robotics},
year = {2017},
publisher = {Cambridge University Press}
}

@Article{	  kalman1960new,
  author	= {Kalman, Rudolph},
  title		= {A New Approach to Linear Filtering and
		  Prediction Problems},
  journal	= {{J}ournal of {B}asic {E}ngineering},
  volume	= {82},
  number	= {1},
  pages		= {35-45},
  year		= {1960}
}

@inproceedings{gordon1993novel,
  title={Novel Approach to Nonlinear/non-{G}aussian {B}ayesian State Estimation},
  author={Gordon, Neil J and Salmond, David J and Smith, Adrian FM},
  booktitle={{IEE} {P}roceedings {F} {R}adar and {S}ignal {P}rocessing},
  volume={140},
  pages={107--113},
  year={1993},
}

@incollection{neal2011mcmc,
  title={{MCMC} Using {H}amiltonian Dynamics},
  author={Neal, Radford},
  booktitle={Handbook of Markov Chain Monte Carlo},
  pages={113--162},
  year={2011},
  publisher={CRC Press}
}

@Article{	  jordan1999introduction,
  title		= {An Introduction to Variational Methods for
		  Graphical Models},
  author	= {Jordan, Michael I and Ghahramani, Zoubin and Jaakkola,
		  Tommi S and Saul, Lawrence K},
  journal	= {{M}achine {L}earning},
  volume	= {37},
  pages		= {183--233},
  year		= {1999},
  publisher	= {{S}pringer}
}

@ARTICLE{yi2025spf,
  author={Yi, Yinzhuang and Cortés, Jorge and Atanasov, Nikolay},
  journal={IEEE Control Systems Letters}, 
  title={Constrained Variational Inference via Safe Particle Flow}, 
  year={2025},
  volume={9},
  number={},
  pages={2579-2584},
  }

@article{chamon2024constrained,
  title={Constrained Sampling with Primal-Dual {L}angevin {M}onte {C}arlo},
  author={Chamon, Luiz F and Karimi, Mohammad R and Korba, Anna},
  journal={{Advances in Neural Information Processing Systems}},
  pages={29\kern-0.05em285--29\kern-0.05em323},
  year={2024}
}

@article{tabor2025csvd,
  title={Constrained {S}tein Variational Gradient Descent for Robot Perception, Planning, and Identification}, 
  author={Griffin Tabor and Tucker Hermans},
  year={2025},
  journal={ar{X}iv preprint ar{X}iv:2506.00589}
}

@article{zhang2022sampling,
  title={Sampling in Constrained Domains with Orthogonal-Space Variational Gradient Descent},
  author={Zhang, Ruqi and Liu, Qiang and Tong, Xin},
  journal={Advances in Neural Information Processing Systems},
  pages={37\kern-0.05em108--37\kern-0.05em120},
  year={2022}
}

@INPROCEEDINGS{heiden2022probabilistic,
  author={Heiden, Eric and Denniston, Christopher E. and Millard, David and Ramos, Fabio and Sukhatme, Gaurav S.},
  booktitle={International Conference on Robotics and Automation (ICRA)}, 
  title={Probabilistic Inference of Simulation Parameters via Parallel Differentiable Simulation}, 
  year={2022},
  pages={3638-3645}
}

@inproceedings{liu2023delving,
  title={Delving into Discrete Normalizing Flows on {SO}(3) Manifold for Probabilistic Rotation Modeling},
  author={Liu, Yulin and Liu, Haoran and Yin, Yingda and Wang, Yang and Chen, Baoquan and Wang, He},
  booktitle={Proceedings of the IEEE/CVF Conference on Computer Vision and Pattern Recognition (CVPR)},
  pages={21264--21273},
  year={2023}
}

@inproceedings{mathieu2020riemannian,
 author = {Mathieu, Emile and Nickel, Maximilian},
 booktitle = {Advances in Neural Information Processing Systems},
 editor = {H. Larochelle and M. Ranzato and R. Hadsell and M.F. Balcan and H. Lin},
 pages = {2503--2515},
 title = {{R}iemannian Continuous Normalizing Flows},
 volume = {33},
 year = {2020}
}

@article{ma2021there,
  title={Is There an Analog of {N}esterov Acceleration for Gradient-Based {MCMC}?},
  author = {Yi-An Ma and Niladri S. Chatterji and Xiang Cheng and Nicolas Flammarion and Peter L. Bartlett and Michael I. Jordan},
  volume = {27},
  journal = {Bernoulli},
  number = {3},
  pages = {1942 -- 1992},
  year = {2021},
}

@article{chen2023gradient,
  title={Gradient Flows for Sampling: Mean-Field Models, {G}aussian Approximations and Affine Invariance},
  author={Chen, Yifan and Huang, Daniel Zhengyu and Huang, Jiaoyang and Reich, Sebastian and Stuart, Andrew M},
  journal={ar{X}iv preprint ar{X}iv:2302.11024},
  year={2023}
}

@InProceedings{	  wibisono2017information,
  title		= {Information and Estimation in {F}okker-{P}lanck
		  Channels},
  author	= {Wibisono, Andre and Jog, Varun and Loh, Po-Ling},
  booktitle	= {{IEEE} International Symposium on Information Theory},
  pages		= {2673--2677},
  year		= {2017}
}

@book{lee2012smooth,
  author={Lee, John M},
  title={Introduction to Smooth Manifolds},
  publisher={Springer New York},
  year={2012}
}

@book{hall2013lie,
  title={{L}ie Groups, {L}ie Algebras, and Representations},
  author={Hall, Brian C},
  year={2015},
  publisher={Springer Cham}
}

@article{milnor1976curvatures,
title = {Curvatures of Left Invariant Metrics on {L}ie Groups},
journal = {Advances in Mathematics},
volume = {21},
number = {3},
pages = {293-329},
year = {1976},
author = {John Milnor},
}

@inproceedings{rezende2015variational,
  title={Variational Inference with Normalizing Flows},
  author={Rezende, Danilo and Mohamed, Shakir},
  booktitle={{PMLR} International Conference on Machine Learning},
  pages={1530--1538},
  year={2015},
}

@inproceedings{lambert2022wass,
 author = {Lambert, Marc and Chewi, Sinho and Bach, Francis and Bonnabel, Silv\`{e}re and Rigollet, Philippe},
 title = {Variational Inference via {W}asserstein Gradient Flows},
 booktitle = {{Advances in Neural Information Processing Systems}},
 volume = {35},
 pages = {14434--14447},
 year = {2022},
}

@inproceedings{ester1996density,
  title={A Density-Based Algorithm for Discovering Clusters in Large Spatial Databases with Noise},
  author={Ester, Martin and Kriegel, Hans-Peter and Sander, J{\"o}rg and Xu, Xiaowei and others},
  booktitle={kdd},
  volume={96},
  number={34},
  pages={226--231},
  year={1996}
}
    
\end{document}